\documentclass[11pt]{article}

\usepackage[margin=1in]{geometry}
\usepackage{amsmath,amssymb,amsthm}
\usepackage{array}
\usepackage{tikz}
\usepackage{hyperref}
\hypersetup{pdftitle={The I-Ching table as an extremal Latin square: dimension, minimum weight and hulls of binary codes},pdfauthor={Jon-Lark Kim}}

\theoremstyle{plain}
\newtheorem{theorem}{Theorem}[section]
\newtheorem{proposition}[theorem]{Proposition}
\newtheorem{lemma}[theorem]{Lemma}
\newtheorem{corollary}[theorem]{Corollary}

\theoremstyle{definition}
\newtheorem{definition}[theorem]{Definition}
\newtheorem{example}[theorem]{Example}

\theoremstyle{remark}
\newtheorem{remark}[theorem]{Remark}

\DeclareMathOperator{\wt}{wt}
\DeclareMathOperator{\rank}{rank}
\newcommand{\F}{\mathbb F}
\newcommand{\Z}{\mathbb Z}
\newcommand{\Q}{\mathbb Q}
\newcommand{\C}{\mathcal C}

\newcommand{\Hull}{\operatorname{Hull}}
\newcommand{\Gen}{\Gamma}   

\title{The I-Ching table as an extremal Latin square: dimension, minimum weight
and hulls of binary codes}
\author{Jon-Lark Kim \\
Department of Mathematics, Sogang University \\
Institute for Mathematical and Data Sciences, Sogang University \\
Seoul, Korea 04107}
\date{}

\begin{document}

\maketitle

\begin{abstract}
To every Latin square $L$ of order $q$ we associate the binary code $\C_L$ cut out
by the parity checks along the rows, the columns and the symbol classes of $L$;
equivalently, $\C_L$ is the dual of the binary code of the $3$-net of $L$. The
$64$ hexagrams of the I-Ching form an $8\times 8$ table indexed by the lower and
the upper trigram, that is, by $\F_2^3$; labelling each hexagram $(u,v)$ by the
bitwise sum $u+v$ of its two trigrams turns this table into the addition table
of $\F_2^3$. For $G=\F_2^m$ and $q=2^m$ we call the code of the Latin square
$L(u,v)=u+v$ the row-column-dyadic code $\C_{\mathrm{RCD}}(m)$; it has parameters
$[2^{2m},2^{2m}-3\cdot 2^m+m+2,4]$.
Our main results show that the I-Ching table is extremal in the family
$\{\C_L\}$. Up to isotopy it is the unique Latin square of order $2^m$
maximizing $\dim\C_L$ and, since the minimum weight words of $\C_L$ are exactly
the intercalates of $L$, the unique one maximizing the number $A_4(\C_L)$ of
minimum weight words, which equals $q^2(q-1)/4$. On the dual side we prove by a
character sum estimate that the minimum weight words of
$\C_{\mathrm{RCD}}(m)^\perp$ are exactly the incidence vectors of the rows,
columns and dyadic diagonals, so that the trivial bound $d(\C_L^\perp)\le q$ is
attained and the full automorphism group is $G^2\rtimes(GL(m,2)\times S_3)$. In
contrast, for every $m\ge 3$ we exhibit a Latin square of order $2^m$ whose net
code has minimum weight $4$. We also show that
$\dim\Hull(\C_L)=3q-4-\dim\operatorname{Hom}(G,\F_2)$ for every Latin square of
even order $q$.
\end{abstract}



\section{Introduction}

Let $L$ be a Latin square of order $q$, that is, a $q\times q$ array on a symbol
set $G$ of size $q$ in which every symbol occurs exactly once in each row and
exactly once in each column; we index the rows and the columns by $G$ as well,
so that the cells form the set $G\times G$. The cells of $L$ are partitioned in three ways, by
rows, by columns and by symbols. To $L$ we associate the binary code
$\C_L\subseteq\F_2^{G\times G}$ cut out by the parity checks along the rows, the
columns and the symbol classes of $L$. Explicitly, a binary vector
$x=(x_{u,v})_{(u,v)\in G\times G}$ indexed by the cells belongs to $\C_L$ if and
only if it satisfies the $3q$ linear equations
\[
\sum_{v\in G}x_{u,v}=0\ \ (u\in G),\qquad
\sum_{u\in G}x_{u,v}=0\ \ (v\in G),\qquad
\sum_{(u,v):\,L(u,v)=t}x_{u,v}=0\ \ (t\in G)
\]
over $\F_2$, one for each row, each column and each symbol; that is, $x$ has an
even number of ones in every row, in every column and on the $q$ cells carrying
any given symbol. In other words, $\C_L$ is the kernel of the $3q\times q^2$
matrix whose rows are the characteristic vectors of the rows, columns and
symbol classes of $L$. Those characteristic vectors are the lines of the
\emph{$3$-net} of $L$: the incidence structure whose points are the $q^2$ cells
and whose lines are the $q$ rows, the $q$ columns and the $q$ symbol classes,
three parallel classes of $q$ lines each, any two lines from different classes
meeting in exactly one cell (Definition~\ref{def:net}). So $\C_L$ is the dual
of the binary code of the $3$-net, the code spanned by its lines. These codes
are classical objects. Moorhouse~\cite{Moorhouse91} introduced
the codes of Bruck nets and computed their $p$-ranks in terms of characters of the
coordinatising loop. Dougherty~\cite{Dougherty93, Dougherty96} and
Peeters~\cite{Peeters95} developed the subject further, with applications to the
embeddability of projective planes and to the nonexistence of pairs of orthogonal
Latin squares of order six~\cite{Dougherty94}.

That literature is concerned almost exclusively with the rank, that is, with the
dimension of $\C_L$. What appears not to have been examined is the behaviour of
these codes as \emph{codes}. The present paper takes up that question, and our
results are the following.

The minimum weight codewords of $\C_L$ admit a purely combinatorial description:
they are exactly the intercalates of $L$, the $2\times2$ Latin subsquares
(Theorem~\ref{thm:d4}). Hence $d(\C_L)=4$ precisely when $L$ has an intercalate,
and $d(\C_L)\ge6$ otherwise. For the hull we prove that
\[
\dim\Hull(\C_L)=3q-4-h(L)
\]
for every Latin square of even order $q$, where $h(L)$ is the invariant governing
the dimension (Theorem~\ref{thm:hullL}); we describe the hull explicitly and show that
$d(\Hull(\C_L))\le\min\{2q,3q-6\}$ with equality for the I-Ching table
(Theorem~\ref{thm:hull-dyadic}). Comparing this with the
code $H_2(\mathcal N)$ generated by differences of parallel lines, which
Dougherty~\cite{Dougherty93,Dougherty96} studies alongside the hull, we settle
for $3$-nets of even order the one case his results leave open, that of a
$k$-net with $k\equiv1$ modulo $p$: the codimension of $H_2$ in the hull is one
unless $q\equiv2\pmod4$ and $L$ has a subsquare of order $q/2$, in which case the
two codes coincide (Theorem~\ref{thm:hullvsH}). This determines $\dim H_2$ for
every Latin square of even order (Corollary~\ref{cor:dimH2}) and recovers
Dougherty's order-six computation. On the dual side the situation turns
out to be a genuine dichotomy. The lines of the net have weight $q$, so
$d(\C_L^\perp)\le q$; we show that for every $m\ge3$ there is a Latin square of
order $2^m$ with $d(\C_L^\perp)=4$ (Theorem~\ref{thm:cex}), so that the minimum
weight of a binary net code is not bounded below by the order of the net. The tool
in both directions is a closed formula for the weight of an arbitrary dual
codeword (Lemma~\ref{lem:wtformula}).

All of this applies in particular to one distinguished Latin square. Take
$q=2^m$, let $G=\F_2^m$ and let $L(u,v)=u+v$ be the addition table. For $m=3$ the
cells of this $8\times8$ array, whose rows and columns are indexed by $\F_2^3$,
are exactly the $64$ hexagrams of the I-Ching or Book of Changes in the Fu-Xi
arrangement~\cite{WilhelmWilhelm_1995}. Indeed a hexagram is a stack of six
Yin--Yang lines, hence a vector of $\F_2^6$ once a broken Yin line is encoded by
$0$ and a solid Yang line by $1$; splitting it into its lower and upper trigrams
writes it as a pair $(u,v)\in\F_2^3\times\F_2^3$, the cell in row $u$ and column
$v$. The entry $L(u,v)=u+v$ of the Latin square is not the hexagram itself but
its dyadic-shift label, the bitwise sum $u+v\in\F_2^3$ of its two trigrams,
their exclusive or, which is again a trigram; this is the dyadic operation of
the classical table. The three partitions above are then the rows,
the columns and the dyadic diagonals of the hexagram table, and $\C_L$ is the
code we call $\C_{\mathrm{RCD}}(m)$.

The point of the paper is that this particular square is not an arbitrary
member of the family $\{\C_L\}$ but an extremal one.
Among all Latin squares of order $2^m$ it is, up to isotopy, the unique one
maximising $\dim\C_L$, equivalently minimising the $2$-rank of its net
(Corollary~\ref{cor:extremal}, a consequence of Moorhouse's theorem). Its code
has the smallest possible minimum distance $4$ together with the largest possible
number $q^2(q-1)/4$ of minimum weight words, and up to isotopy it is the only
Latin square of order $2^m$ with that many (Proposition~\ref{prop:Imax}); this is
because every nonzero element of $\F_2^m$ is an involution. On the dual side the
trivial upper bound $d(\C_L^\perp)\le q$ is attained, and we prove by a character
sum estimate that the minimum weight words of $\C_{\mathrm{RCD}}(m)^\perp$ are
precisely the incidence vectors of the rows, the columns and the dyadic diagonals
(Theorem~\ref{thm:dyadicmin}); this description can also be deduced from the
classical one for the code of the Desarguesian plane $AG(2,q)$, as explained
after the proof. The value $d(\C_L^\perp)=q$ is not special to the
I-Ching table: it holds for every square of order $8$ we examined except those
built as in Theorem~\ref{thm:cex}, which have $d(\C_L^\perp)=4$. This last result has
a consequence beyond the extremality statement: it verifies the hypothesis under
which the automorphism group of $\C_{\mathrm{RCD}}(m)$ can be identified with the
paratopism group of the elementary abelian group table, that is, with the
automorphism group of the associated $3$-net, and so determines that group
completely as
\[
\operatorname{Aut}\bigl(\C_{\mathrm{RCD}}(m)\bigr)\cong G^{2}\rtimes\bigl(GL(m,2)\times S_3\bigr),
\]
of order $6\cdot2^{2m}\prod_{i=0}^{m-1}(2^m-2^i)$; see Corollary~\ref{cor:aut}.
Alongside $\C_{\mathrm{RCD}}(m)$ we treat the code $\C_{\mathrm{RC}}(m)$ obtained
from the rows and the columns alone, which is the code of the underlying $2$-net;
its rank is $2q-1$ for every table, so that the entire dependence on the
arrangement is carried by the third parallel class.

The $64$-element algebra underlying the hexagram table has been studied
elsewhere, notably for the $64$ codons of the genetic code, which carry
Galois-field and dyadic-group
structures~\cite{SanchezLie2006,SanchezGF64_2005,Jose24_2012,HuPetoukhovPetukhova2017};
algebraic treatments of the hexagrams themselves are given
in~\cite{Goldenberg,YanzhongLi}. In all of these accounts the table is
described, but not measured. The coding-theoretic viewpoint of the present
paper supplies invariants: the minimum weight, the dual minimum weight, the hull
dimension and the order of the automorphism group of the code are numbers
attached to the arrangement, and
they can be compared with the corresponding numbers for the other Latin squares
of the same order. It is in this sense that the classical arrangement of the
I-Ching will be shown to be extremal. A coding-theoretic study of the hexagrams
of a different kind is carried out in~\cite{KimHexagram}: there each hexagram is
a vector of $\F_2^6$, so that the codes have length $6$, and the binary
$[6,3,3]$ codes containing the largest possible number of doubled trigrams are
shown to be a shortened Hamming code and its dual. In the present paper the
hexagrams are instead the $64$ coordinate positions, and the codes have
length $64$.

The paper is organized as follows. Section~\ref{sec:prelim} recalls the
coding-theoretic notions, nets and their correspondence with Latin squares, and
presents the I-Ching table in that language. Section~\ref{sec-codes-G-G} treats
the row-column and row-column-dyadic codes: their parameters, their duals,
their automorphism groups and their hulls. Section~\ref{sec:latin} contains the
main results: it places the row-column-dyadic code inside the family of codes
of Latin squares, proves the extremality of the I-Ching table, determines the
minimum weight words on both sides, and completes the determination of the
automorphism group. The statements proved in this paper have been formalised
in the proof assistant Lean~4~\cite{Lean4}; the scope of this verification is
described after the Conclusion.

\section{Preliminaries}\label{sec:prelim}

This section recalls the coding-theoretic notions used in the paper, introduces
incidence codes and nets together with their correspondence with Latin squares,
and then presents the I-Ching table in that language.

\subsection{Basic coding-theoretic definitions}

We refer to~\cite{HuffmanKimSole,HuffmanPless,MacWilliamsSloane} for basic
facts from coding theory. A \emph{linear code} of length $n$ over a finite
field $K$ is a subspace $\C\subseteq K^n$; it has parameters $[n,k,d]_K$, or
$[n,k,d]$ when $K=\F_2$, if $\dim_K\C=k$ and its minimum Hamming weight
$d(\C)=\min\{\wt(c):0\ne c\in\C\}$ equals $d$. A matrix $H$ is a
\emph{parity-check matrix} for $\C$ if $\C=\ker H$; then
$\dim_K\C=n-\rank_KH$, and the \emph{dual code} $\C^\perp$, taken with respect
to $\langle x,y\rangle=\sum_ix_iy_i$, is the row space of $H$. A code $\C$ is
\emph{self-orthogonal} if $\C\subseteq\C^\perp$ and \emph{self-dual} if
$\C=\C^\perp$. The \emph{hull} of $\C$ is $\Hull(\C)=\C\cap\C^\perp$; since
$\Hull(\C)=\Hull(\C^\perp)$, the hull dimension is an invariant of the dual
pair. A code is \emph{even} if all of its codewords have even weight; over
$\F_2$ a self-orthogonal code is necessarily even. Two binary codes are
\emph{equivalent} if one is obtained from the other by a permutation of the
coordinates, and the \emph{automorphism group} of a binary linear code $\C$ is
the group of all coordinate permutations preserving $\C$.

We shall use the following standard fact about a binary linear code
$\C\le\F_2^n$ of dimension $k$.

\begin{lemma}\label{lem:gramrank}
Let $\C\leq \F_2^n$ be a binary linear code with full-rank generator
matrix $\Gen\in\F_2^{k\times n}$.  Then
\[
        \rank(\Gen\Gen^T)
        =
        k-\dim \Hull(\C).
\]
\end{lemma}

This is standard: $\Gen\Gen^T$ is the matrix, in the chosen generator basis, of the
bilinear form induced on $\C$ by the ambient inner product, and the radical of
that form is $\C\cap\C^\perp=\Hull(\C)$.

\subsection{Incidence codes, nets, and Latin squares}\label{sec:nets-prelim}

\begin{definition}\label{def:incidence}
Let $\Omega$ be a finite set and let $\mathcal B$ be a family of subsets of $\Omega$.  The
{\it incidence code} associated with $\mathcal B$ over a field $K$ is
\[
        \C(\Omega,\mathcal B)_K
        =
        \left\{x=(x_p)_{p\in\Omega}\in K^\Omega:
        \sum_{p\in B}x_p=0\text{ for every }B\in\mathcal B
        \right\}.
\]
Equivalently, $\C(\Omega,\mathcal B)_K$ is the kernel of the incidence matrix whose rows
are indexed by the blocks $B\in\mathcal B$ and whose columns are indexed by the points
$p\in\Omega$.
\end{definition}

All the incidence structures occurring below are nets, so we recall the
definition; we follow \cite{Dougherty96}.

\begin{definition}\label{def:net}
Let $k\ge 1$ and $n\ge 2$. A \emph{$k$-net of order $n$} is an incidence structure
consisting of $n^2$ points and $nk$ lines such that
\begin{enumerate}
\item[(i)] every line contains exactly $n$ points;
\item[(ii)] parallelism, where two lines are called parallel when they are equal
or disjoint, is an equivalence relation on the set of lines;
\item[(iii)] there are exactly $k$ parallel classes, each consisting of $n$ lines;
\item[(iv)] two non-parallel lines meet in exactly one point.
\end{enumerate}
Each parallel class is thus a partition of the point set into $n$ lines. An
$(n+1)$-net of order $n$ is the same thing as an affine plane of order $n$.
\end{definition}

A $k$-net is called \emph{Desarguesian} if it is a subnet of a Desarguesian
affine plane $AG(2,q)$, that is, if its parallel classes are $k$ of the $q+1$
directions of $AG(2,q)$; necessarily $n=q$ is a prime power. For $k=3$ this can be
made explicit. Choosing the directions $x=a$, $y=b$ and $y-mx=c$ with $m\ne0$, the
cell in row $a$ and column $b$ carries the symbol $c=b-ma$, and after relabelling
the rows by $a'=-ma$ this is the addition table $L(a',b)=a'+b$ of $(\F_q,+)$.
Hence a $3$-net of order $q=p^{e}$ is Desarguesian if and only if it is
coordinatised by the elementary abelian group $\Z_p^{e}$, and for prime order the
Desarguesian $3$-nets are exactly the cyclic ones. All other $3$-nets are called
\emph{non-Desarguesian}; for order $8$, these are the ones coordinatised by
$\Z_8$, $\Z_4\times\Z_2$, $D_4$, $Q_8$, or by a loop not isotopic to $\F_2^3$
(isotopic groups are isomorphic, so among the groups of order $8$ only $\F_2^3$
gives the Desarguesian net).

\begin{definition}\label{def:netcode}
The \emph{binary code} $\C_2(\mathcal N)$ of a net $\mathcal N$ is the $\F_2$-span,
inside $\F_2^{\Omega}$ with $\Omega$ the point set, of the characteristic vectors
$\mathbf 1_\ell$ of the lines $\ell$ of $\mathcal N$. Its dimension is called the
\emph{$2$-rank} of $\mathcal N$ and written $\rank_2\mathcal N$; it is the rank
over $\F_2$ of the point-line incidence matrix. \end{definition}

The two constructions of Definitions~\ref{def:incidence} and \ref{def:netcode} are
dual to each other, and every code in this paper is obtained from
Definition~\ref{def:incidence} by a suitable choice of $\mathcal B$. We record
this once, so that it need not be repeated.

\begin{lemma}\label{lem:incidence-dual}
Let $\Omega$ be a finite set, $\mathcal B$ a family of subsets, and $A$ the
$|\mathcal B|\times|\Omega|$ incidence matrix of the pair. Then
\[
\C(\Omega,\mathcal B)_K=\ker A=\bigl(\langle \mathbf 1_B:B\in\mathcal B\rangle\bigr)^{\perp},
\]
so that $\C(\Omega,\mathcal B)_K$ and the span of the characteristic vectors of the
blocks are duals of one another. In particular, if $\mathcal N$ is a net with
point set $\Omega$ and line set $\mathcal B$, then
$\C(\Omega,\mathcal B)_{\F_2}=\C_2(\mathcal N)^{\perp}$ and
\[
\dim \C(\Omega,\mathcal B)_{\F_2}=|\Omega|-\rank_2\mathcal N .
\]
\end{lemma}

\begin{proof}
The condition $\sum_{p\in B}x_p=0$ says exactly that $\langle \mathbf 1_B,x\rangle=0$,
and $\mathbf 1_B$ is the row of $A$ indexed by $B$. Hence $x$ lies in
$\C(\Omega,\mathcal B)_K$ if and only if $x$ is orthogonal to every row of $A$,
that is, to the row space of $A$. The last assertion follows since the row space
of $A$ over $\F_2$ is $\C_2(\mathcal N)$, of dimension $\rank_2\mathcal N$.
\end{proof}

The two families of codes studied in this paper arise this way, as will be checked
explicitly in Sections~\ref{sec:rc} and~\ref{sec:rcd}: the rows and the columns of
the $q\times q$ table form a $2$-net of order $q$ whose incidence code is the
row-column code, and adjoining the dyadic diagonals as a third parallel class
gives a $3$-net whose incidence code is the row-column-dyadic code. Both are instances of the following standard
correspondence, which underlies Section~\ref{sec:latin}.

\begin{proposition}\label{prop:net-latin}
Let $q\ge2$. Labelled $3$-nets of order $q$, that is, $3$-nets together with an
ordering $\mathcal A,\mathcal B,\mathcal C$ of the three parallel classes and a
labelling of the lines of each class by the elements of a fixed set $G$ of size
$q$, are in bijection with Latin squares of order $q$ on the symbol set $G$.
\end{proposition}

\begin{proof}
Given a Latin square $L$, take the $q^2$ cells as points and, for $u,v,t\in G$,
the sets
\[
R_u=\{(u,y):y\in G\},\quad C_v=\{(x,v):x\in G\},\quad T_t=\{(x,y):L(x,y)=t\}
\]
as lines; the Latin property is exactly axiom (iv), and we write
$\mathcal N_3(L)$ for this $3$-net. Conversely, in a labelled $3$-net with lines
$A_u,B_v,C_t$ every point lies on one line of each class, the points
correspond bijectively to the pairs $(u,v)$ by (iv), and setting $L(u,v)=t$ when
the point $A_u\cap B_v$ lies on $C_t$ defines a Latin square, again by (iv). The
two constructions are mutually inverse; see~\cite[Ch.~8]{DenesKeedwell}.
\end{proof}

\begin{remark}\label{rem:net-latin}
The correspondence is a bijection only after the parallel classes have been
ordered and labelled. Forgetting these choices, isomorphism classes of $3$-nets
correspond to \emph{main classes} of Latin squares, that is, to classes under row,
column and symbol permutations together with the six conjugacy operations
permuting the roles of rows, columns and symbols. Consequently any invariant of
the net, such as the $2$-rank of Definition~\ref{def:netcode}, is automatically an
invariant of the main class of $L$; this is used in Remark~\ref{rem:loop}(iii) and
in Corollary~\ref{cor:extremal}.

More generally, a set of $k$ mutually orthogonal Latin squares
$L_1,\dots,L_k$ of order $q$ corresponds in the same way to a $(k+2)$-net of
order $q$, the symbol classes of the $L_i$ supplying $k$ further parallel
classes: axiom (iv) for the symbol classes of $L_i$ and $L_j$ is their
orthogonality, restated. The case $k=q-1$ gives an affine plane.
See~\cite[Ch.~5]{DenesKeedwell} or \cite[Ch.~8]{BethJungnickelLenz}.
\end{remark}

An \emph{intercalate} of a Latin square $L$ is a $2\times 2$ Latin subsquare,
that is, a pair of rows $u\neq u'$ and a pair of columns $v\neq v'$ with
$L(u,v)=L(u',v')$ and $L(u,v')=L(u',v)$; equivalently, a Latin trade of volume
$4$ \cite{Cavenagh08}. We write $I(L)$ for the number of intercalates of $L$.

\subsection{The I-Ching table as a Latin square}\label{sec:iching-prelim}

\begin{figure}[h]
\centering
\begin{tikzpicture}[x=1cm,y=0.42cm,line width=1.1pt]
    \node[anchor=east] at (-0.2,6.0) {Yang line $=1$};
    \draw (0,6.0) -- (1.6,6.0);
    \node[anchor=east] at (-0.2,4.8) {Yin line $=0$};
    \draw (0,4.8) -- (0.65,4.8);
    \draw (0.95,4.8) -- (1.6,4.8);

    \node at (4.0,6.55) {trigram};
    \draw (3.2,5.8) -- (4.8,5.8);
    \draw (3.2,4.9) -- (3.85,4.9);
    \draw (4.15,4.9) -- (4.8,4.9);
    \draw (3.2,4.0) -- (4.8,4.0);
    \node at (4.0,3.25) {$(1,0,1)\in\F_2^3$};

    \node at (8.2,6.55) {hexagram};
    \draw (7.4,5.8) -- (9.0,5.8);
    \draw (7.4,4.9) -- (8.05,4.9);
    \draw (8.35,4.9) -- (9.0,4.9);
    \draw (7.4,4.0) -- (9.0,4.0);
    \draw (7.4,3.1) -- (9.0,3.1);
    \draw (7.4,2.2) -- (8.05,2.2);
    \draw (8.35,2.2) -- (9.0,2.2);
    \draw (7.4,1.3) -- (8.05,1.3);
    \draw (8.35,1.3) -- (9.0,1.3);
    \draw[dashed] (7.15,3.55) -- (9.25,3.55);
    \node[anchor=west] at (9.45,4.85) {upper trigram};
    \node[anchor=west] at (9.45,2.25) {lower trigram};
    \node at (8.2,0.55) {$(0,0,1,1,0,1)\in\F_2^6$ };
\end{tikzpicture}

\caption{Binary convention for I-Ching hexagrams}
\label{fig:hexagram-diagram}
\end{figure}
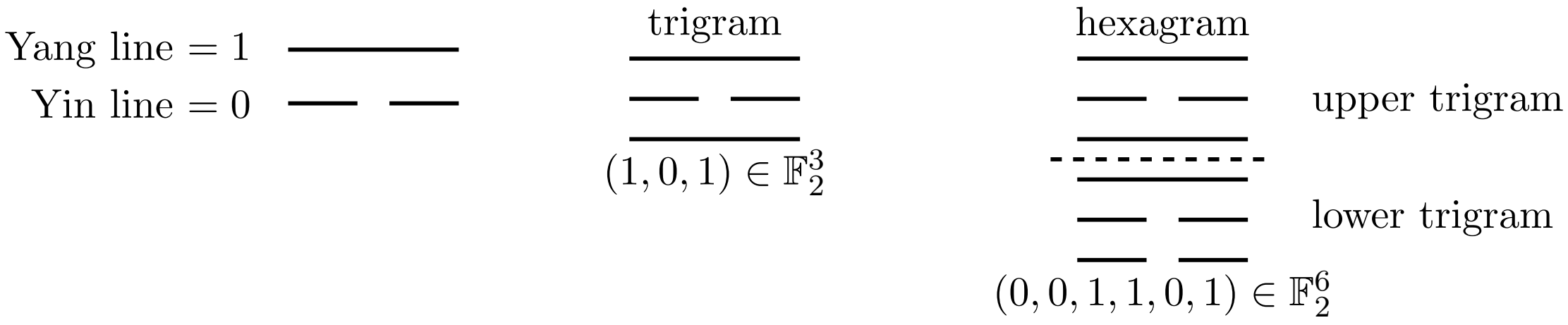

The I-Ching hexagrams are built from two kinds of lines; we encode a broken
Yin line by $0$ and a solid Yang line by $1$. A \emph{trigram} is a stack of
three such lines, hence a vector of $\F_2^3$, and a \emph{hexagram} is a stack
of six, hence a vector $h=(h_1,\dots,h_6)\in\F_2^6$, which may also be viewed
as a pair of trigrams (Figure~\ref{fig:hexagram-diagram}). The choice of
reading convention (bottom-to-top or top-to-bottom) only permutes the six
coordinates and does not affect the code parameters studied below.

The set of hexagrams is thus $\F_2^6=\F_2^3\times\F_2^3$, a hexagram being a
pair $(u,v)$ of trigrams. More generally we replace the trigram space $\F_2^3$
by $G=\F_2^m$, with $q=|G|=2^m$, and use the coordinate set $\Omega_m=G\times G$;
the case $m=3$ is the ordinary $64$-hexagram table.

\begin{definition}\label{def:dyadic}
Let $G=\F_2^m$.  For an element $(u,v)\in G\times G$, its {\it dyadic-shift label} is
\[
        u+v\in G,
\]
the bitwise sum, or exclusive or, of $u$ and $v$, where addition is
componentwise modulo $2$. Thus the label of a hexagram is again a trigram, an
element of $G=\F_2^m$, and is to be distinguished from the hexagram
$(u,v)\in G\times G$ itself.  For $t\in G$, the corresponding dyadic
diagonal is
\[
        D_t=\{(u,v)\in G\times G:u+v=t\}.
\]
\end{definition}

The dyadic-shift labels turn the trigram table into a Latin square, and this is
the observation on which the whole paper rests.

\begin{proposition}\label{prop:iching-latin}
Let $G=\F_2^m$ and let $M$ be the $q\times q$ array whose cell in row $u$ and
column $v$ carries the dyadic-shift label $u+v$. Then $M$ is the Latin square
$L(u,v)=u+v$, namely the Cayley table of the elementary abelian group
$\F_2^m$, and its dyadic diagonals $D_t$ are its symbol classes. For $m=3$, $M$ is
the Fu-Xi arrangement of the $64$ hexagrams.
\end{proposition}

\begin{proof}
For fixed $u$ the map $v\mapsto u+v$ is a bijection of $G$, so each symbol occurs
exactly once in row $u$, and symmetrically in each column; thus $M$ is a Latin
square. Its symbol class for $t\in G$ is $\{(u,v):u+v=t\}=D_t$.
\end{proof}

\begin{remark}\label{rem:dyadic-sym}
The label $u+v$ is symmetric in $u$ and $v$, whereas the hexagrams $(u,v)$ and
$(v,u)$ are different cells of the table whenever $u\ne v$. There is no
conflict: the Latin square $M$ records at each cell not the hexagram sitting
there but the dyadic diagonal passing through it. Exchanging the two trigrams
of every hexagram is the transpose $(u,v)\mapsto(v,u)$, which maps each $D_t$
onto itself and accordingly belongs to the automorphism group of
$\C_{\mathrm{RCD}}(m)$: it is the element
$\bigl(\begin{smallmatrix}0&1\\ 1&0\end{smallmatrix}\bigr)$ of the factor
$GL(2,2)\cong S_3$ in Proposition~\ref{prop:natural-subgroup}.
\end{remark}

Consequently the row, column and dyadic-diagonal parity conditions studied in
Section~\ref{sec-codes-G-G} are the conditions attached to the Latin square
$L(u,v)=u+v$ by the general construction of Section~\ref{sec:latin}, and by
Proposition~\ref{prop:net-latin} the associated incidence structure is a $3$-net.

\section{Incidence codes from the trigram table} \label{sec-codes-G-G}

Throughout this section we fix $G=\F_2^m$, $q=|G|=2^m$ and $\Omega_m=G\times G$,
and for $u,v,t\in G$ we consider the row, column and dyadic-diagonal blocks
\[
R_u=\{(u,y):y\in G\},\qquad
C_v=\{(x,v):x\in G\},\qquad
D_t=\{(x,y):x+y=t\}.
\]
For a binary code $\C\subseteq\F_2^{\Omega_m}$ we write $\operatorname{Aut}(\C)$
for its coordinate-permutation automorphism group. We treat two incidence codes
in the sense of Definition~\ref{def:incidence}: the code of the $2$-net formed by
the rows and the columns, and the code of the $3$-net obtained by adjoining the
dyadic diagonals. The second is the case $L(u,v)=u+v$ of the general construction
of Section~\ref{sec:latin}, and several statements below are special cases of
results proved there for every Latin square.

\subsection{The row-column code}\label{sec:rc}

\begin{definition}
The \emph{row-column code} $\C_{\mathrm{RC}}(m)\subseteq\F_2^{\Omega_m}$ is the
incidence code of the block family $\{R_u\}_{u\in G}\cup\{C_v\}_{v\in G}$, that
is, the set of binary $q\times q$ arrays with even parity in every row and every
column.
\end{definition}

The blocks are the lines of the $2$-net $\mathcal N_2$ formed by the rows and
the columns, so by Lemma~\ref{lem:incidence-dual} the dual
$\C_{\mathrm{RC}}(m)^{\perp}$ is the net code $\C_2(\mathcal N_2)$. Equivalently,
$\C_{\mathrm{RC}}(m)\cong\operatorname{SPC}(q)\otimes\operatorname{SPC}(q)$ is
the product of two single-parity-check codes of length $q$.

\begin{theorem}\label{thm:rc-dual}
The code $\C_{\mathrm{RC}}(m)$ has parameters $[q^2,(q-1)^2,4]$, and its dual
$\C_{\mathrm{RC}}(m)^\perp$ has parameters $[q^2,2q-1,q]$. For $q\ge3$ the
minimum weight words of $\C_{\mathrm{RC}}(m)^\perp$ are exactly the $2q$
incidence vectors of the rows and columns.
\end{theorem}

\begin{proof}
The only dependency among the $2q$ checks is that the rows and the columns both
sum to the all-one vector, so the checks have rank $2q-1$ and
$\dim\C_{\mathrm{RC}}(m)=(q-1)^2$; a $2\times2$ rectangle has weight $4$, and
the row and column checks exclude weights $1,2,3$. A dual word has the form
$F(u,v)=A(u)+B(v)$ with $A,B:G\to\F_2$; if $A$ takes the value $1$ on $a$ points
and $B$ on $b$ points, then
\[
\wt(F)=a(q-b)+b(q-a).
\]
Replacing $(A,B)$ by $(A+1,B+1)$ does not change $F$, so we may assume $a+b\le q$.
If $b=0$ then $\wt(F)=aq\ge q$, with equality only for $a=1$, and symmetrically
if $a=0$. If $a,b\ge1$ then
$\wt(F)=q(a+b)-2ab\ge (a+b)\bigl(q-\tfrac{a+b}2\bigr)\ge (a+b)\tfrac q2\ge q$, and
equality throughout forces $a=b=1$ and $q=2$.
\end{proof}

\subsection{The row-column-dyadic code}\label{sec:rcd}

\begin{definition}
The \emph{row-column-dyadic code} $\C_{\mathrm{RCD}}(m)\subseteq\F_2^{\Omega_m}$
is the incidence code of the block family
$\{R_u\}_{u\in G}\cup\{C_v\}_{v\in G}\cup\{D_t\}_{t\in G}$, that is, the set of
$x\in\F_2^{\Omega_m}$ with
\[
\sum_{v\in G}x_{u,v}=0\ \ (u\in G),\qquad
\sum_{u\in G}x_{u,v}=0\ \ (v\in G),\qquad
\sum_{u+v=t}x_{u,v}=0\ \ (t\in G).
\]
\end{definition}

The three block families partition $\Omega_m$, and two blocks from different
families meet in exactly one point, since a cell $(u,v)$ is determined by any two
of $u$, $v$ and $u+v$. Thus the blocks are the lines of a $3$-net
$\mathcal N_3$, and $\C_{\mathrm{RCD}}(m)^{\perp}=\C_2(\mathcal N_3)$ by
Lemma~\ref{lem:incidence-dual}.

\begin{lemma}\label{lem:binary-rcd-rank}
The $3q$ row, column and dyadic checks have rank $3q-m-2$. More precisely, the
dependencies among them are exactly the triples
$(D+\alpha,D+\beta,D+\alpha+\beta)$ of coefficient functions on the rows, columns
and diagonals, with $D:G\to\F_2$ linear and $\alpha,\beta\in\F_2$.
\end{lemma}

\begin{proof}
A dependency is a triple of functions $A,B,C:G\to\F_2$ with
$A(u)+B(v)+C(u+v)=0$ for all $u,v\in G$. Setting $v=0$ and $u=0$ gives
$A(u)=C(u)+B(0)$ and $B(v)=C(v)+A(0)$, and substituting back gives
$C(u+v)=C(u)+C(v)+C(0)$. Hence $D=C+C(0)$ is linear, and
$(A,B,C)=(D+A(0),D+B(0),D+A(0)+B(0))$. Conversely every such triple is a
dependency. The dependency space therefore has dimension $m+2$.
\end{proof}

\begin{lemma}\label{lem:char2-dual-weight}
Let $K$ be a field of characteristic $2$ and let $F:G\times G\to K$ be a nonzero
function of the form $F(u,v)=A(u)+B(v)+C(u+v)$ with $A,B,C:G\to K$ arbitrary.
Then $\wt(F)\ge q$.
\end{lemma}

\begin{proof}
If $F(u_0,v_0)\ne 0$, then for every $a\in G\setminus\{0\}$ the identity
$F(u_0,v_0)+F(u_0+a,v_0)+F(u_0,v_0+a)+F(u_0+a,v_0+a)=0$ forces one of the last
three values to be nonzero. As $a$ varies these triples are disjoint and avoid
$(u_0,v_0)$, so the support has size at least $1+(q-1)=q$.
\end{proof}

\begin{theorem}\label{thm:rcd-params}
The code $\C_{\mathrm{RCD}}(m)$ has parameters $[q^2,q^2-3q+m+2,4]$, and its
dual has parameters $[q^2,3q-m-2,q]$.
\end{theorem}

\begin{proof}
The dimensions follow from Lemma~\ref{lem:binary-rcd-rank}. For
$a\in G\setminus\{0\}$ the four cells $(u,v),(u+a,v),(u,v+a),(u+a,v+a)$ meet every
row, column and diagonal evenly, so $d=4$. Every dual word has the form of
Lemma~\ref{lem:char2-dual-weight}, so $d^\perp\ge q$, and a single line has
weight $q$.
\end{proof}

The minimum weight words of $\C_{\mathrm{RCD}}(m)$ are the intercalates of the
dyadic table (Theorem~\ref{thm:d4} and Corollary~\ref{cor:iching-d4}); those of
the dual are the $3q$ lines (Theorem~\ref{thm:dyadicmin}).

\begin{example}\label{ex:rcd-m2}
Let $m=2$, and abbreviate the elements $00,01,10,11$ of $\F_2^2$ by
$0,1,2,3$. The dyadic labels $u+v$ form the array
\[
\begin{pmatrix}
0&1&2&3\\
1&0&3&2\\
2&3&0&1\\
3&2&1&0
\end{pmatrix}.
\]
The $8$ row and column checks give $\C_{\mathrm{RC}}(2)=[16,9,4]$, whose $36$
minimum weight words are all the $2\times2$ rectangles; its weight distribution
is $A_0=1$, $A_4=36$, $A_6=96$, $A_8=246$, $A_{10}=96$, $A_{12}=36$, $A_{16}=1$.
Adjoining the $4$ dyadic checks gives $12$ checks of rank $3q-m-2=8$, so
$\C_{\mathrm{RCD}}(2)=[16,8,4]$ and $\C_{\mathrm{RCD}}(2)^\perp=[16,8,4]$. A
rectangle on rows $\{u,u'\}$ and columns $\{v,v'\}$ survives the dyadic checks
exactly when $u+u'=v+v'$, so only $12$ of the $36$ remain, namely $q^2/4=4$ for
each of the $q-1=3$ nonzero steps $a=u+u'$. The weight distribution of
$\C_{\mathrm{RCD}}(2)$ is
\[
A_0=1,\ A_4=12,\ A_6=64,\ A_8=102,\ A_{10}=64,\ A_{12}=12,\ A_{16}=1,
\]
the same as that of its dual, so $\C_{\mathrm{RCD}}(2)$ is formally self-dual. It
is not self-dual: by Theorem~\ref{thm:hull-rcd} its hull has dimension $6<8$.
\end{example}

\subsection{Automorphism groups} \label{sec-auto}

\begin{theorem}\label{thm:aut-rc}
For $q\ge3$,
$\operatorname{Aut}(\C_{\mathrm{RC}}(m))\cong(S_q\times S_q)\rtimes C_2=S_q\wr S_2$,
of order $2(q!)^2$.
\end{theorem}

\begin{proof}
An automorphism of a code is one of its dual, so it permutes the minimum weight
words of $\C_{\mathrm{RC}}(m)^\perp$, which by Theorem~\ref{thm:rc-dual} are the
rows and the columns. Two rows, or two columns, are disjoint, while a row and a
column meet; hence the automorphism either preserves the set of rows and the set
of columns, and is then $(u,v)\mapsto(\sigma(u),\tau(v))$ with
$\sigma,\tau\in S_G$, or interchanges them, and is then such a map composed with
the transpose. All these maps preserve the code.
\end{proof}

For $q=2$ both $\C_{\mathrm{RC}}(1)$ and $\C_{\mathrm{RCD}}(1)$ are the repetition
code $[4,1,4]$, with automorphism group $S_4$. For $m\ge2$ the dyadic code has
the following natural symmetries: the translations $(u,v)\mapsto(u+a,v+b)$ with
$a,b\in G$, the diagonal maps $(u,v)\mapsto(Tu,Tv)$ with $T\in GL(m,2)$, and the
maps $(u,v)\mapsto(\alpha u+\beta v,\gamma u+\delta v)$ with
$\bigl(\begin{smallmatrix}\alpha&\beta\\ \gamma&\delta\end{smallmatrix}\bigr)\in
GL(2,2)\cong S_3$.

\begin{proposition}\label{prop:natural-subgroup}
The maps just described generate a subgroup
\[
G^2\rtimes\bigl(GL(m,2)\times S_3\bigr)\le\operatorname{Aut}(\C_{\mathrm{RCD}}(m))
\]
of order $6q^2|GL(m,2)|=6\cdot2^{2m}\prod_{i=0}^{m-1}(2^m-2^i)$.
\end{proposition}

\begin{proof}
Translations map each parallel class to itself, since
$(u+a)+(v+b)=(u+v)+(a+b)$. The map $(u,v)\mapsto(Tu,Tv)$ sends $R_u$, $C_v$, $D_t$
to $R_{Tu}$, $C_{Tv}$, $D_{Tt}$. Finally $GL(2,2)$ permutes the three nonzero
linear forms $(u,v)\mapsto u$, $v$, $u+v$ on $G\times G$, hence the three
parallel classes. So all these maps permute the blocks and preserve the code.
\end{proof}

\begin{theorem}\label{thm:aut-conditional}
Let $m\ge2$, and assume that the minimum weight words of
$\C_{\mathrm{RCD}}(m)^\perp$ are precisely the $3q$ incidence vectors of the rows,
columns and dyadic diagonals. Then
$\operatorname{Aut}(\C_{\mathrm{RCD}}(m))\cong G^2\rtimes\bigl(GL(m,2)\times S_3\bigr)$.
\end{theorem}

\begin{proof}
Under the hypothesis, every automorphism of the code permutes the lines of the
$3$-net $\mathcal N_3$, so it is an automorphism of $\mathcal N_3$ as an
incidence structure. Recall that an \emph{autotopism} of a Latin square $L$ is a
triple $(\alpha,\beta,\gamma)$ of bijections of the rows, the columns and the
symbols with $\gamma(L(u,v))=L(\alpha(u),\beta(v))$, and a \emph{paratopism} is
an autotopism followed by one of the six conjugacy operations permuting the roles
of rows, columns and symbols. The automorphism group of the $3$-net of $L$ is its
paratopism group, which for the table of an elementary abelian group $G$ is
$G^2\rtimes\bigl(\operatorname{Aut}(G)\times S_3\bigr)$ with
$\operatorname{Aut}(G)=GL(m,2)$: an autotopism satisfies
$\gamma(u+v)=\alpha(u)+\beta(v)$, and putting $v=0$, then $u=0$, shows that
$\alpha$, $\beta$ and $\gamma$ differ by constants from one additive map. The
reverse inclusion is Proposition~\ref{prop:natural-subgroup}.
\end{proof}

The hypothesis of Theorem~\ref{thm:aut-conditional} is verified in
Theorem~\ref{thm:dyadicmin}, so the conclusion holds unconditionally
(Corollary~\ref{cor:aut}). For the I-Ching table, $m=3$, this gives
$|\operatorname{Aut}(\C_{\mathrm{RC}}(3))|=2(8!)^2=3\,251\,404\,800$ and
$|\operatorname{Aut}(\C_{\mathrm{RCD}}(3))|=64\cdot168\cdot6=64\,512$: the dyadic
checks cut the symmetry of the $q\times q$ grid down to the affine symmetry of the
elementary abelian group table.

\subsection{Hulls}\label{sec-hull-inc}

\begin{theorem}\label{thm:hull-rcd}
For all $m\ge1$,
\[
\dim\Hull(\C_{\mathrm{RC}}(m))=2q-3,\qquad
\dim\Hull(\C_{\mathrm{RCD}}(m))=3q-m-4.
\]
\end{theorem}

\begin{proof}
Since $\Hull(\C)=\Hull(\C^\perp)$, Lemma~\ref{lem:gramrank} applied to the dual
gives $\dim\Hull(\C)=\dim\C^\perp-\rank$ of the Gram matrix of any spanning set
of $\C^\perp$. Take as spanning set the $s q$ lines, $s=2$ or $3$, listed class by
class. A line has $q\equiv0\pmod2$ points, two lines of one class are disjoint,
and two lines of different classes meet once, so the Gram matrix is
$(J_s-I_s)\otimes J_q$, of rank $\rank(J_s-I_s)\cdot\rank(J_q)=2\cdot1=2$ over
$\F_2$. Hence the hull dimensions are $(2q-1)-2$ and $(3q-m-2)-2$.
\end{proof}

The second formula is the case $h(L)=m$ of Theorem~\ref{thm:hullL}.

\section{Latin square codes and the I-Ching as an extremal case}\label{sec:latin}

\subsection{The code of a Latin square}

Let $L$ be a Latin square of order $q$ with rows, columns and symbols indexed by a
set $G$ of size $q$; thus $L(u,v)$ denotes the symbol in cell $(u,v)$. Recall that
$L$ is equivalent to a loop $(G,*)$ via $u*v=L(u,v)$ after normalisation, and, by
Proposition~\ref{prop:net-latin}, to a $3$-net $\mathcal N_3(L)$ of order $q$
whose $q^2$ points are the cells and whose $3q$ lines are the three parallel
classes
\[
R_u=\{(u,y):y\in G\},\qquad
C_v=\{(x,v):x\in G\},\qquad
T_t=\{(x,y):L(x,y)=t\}.
\]

\begin{definition}\label{def:CL}
The \emph{binary Latin square code} of $L$ is the set $\C_L$ of all
$x\in\F_2^{G\times G}$ satisfying
\[
\sum_{v\in G}x_{u,v}=0\ \ (u\in G),\qquad
\sum_{u\in G}x_{u,v}=0\ \ (v\in G),\qquad
\sum_{L(u,v)=t}x_{u,v}=0\ \ (t\in G).
\]
\end{definition}

These are the incidence conditions for the line set of $\mathcal N_3(L)$, so
by Lemma~\ref{lem:incidence-dual} $\C_L=\C_2(\mathcal N_3(L))^{\perp}$, where
$\C_2(\mathcal N)$ is the binary code of a net as in
Definition~\ref{def:netcode}, studied in this context by
Moorhouse~\cite{Moorhouse91}; taking $L(u,v)=u+v$ on $\F_2^m$ recovers
$\C_{\mathrm{RCD}}(m)$, since then $T_t=D_t$ by
Proposition~\ref{prop:iching-latin}. In particular
\[
\dim \C_L^{\perp}=\rank_2\mathcal N_3(L),\qquad
\dim\C_L=q^2-\rank_2\mathcal N_3(L),
\]
and maximising the dimension of $\C_L$ is the same as minimising the $2$-rank.

The qualifier ``over $\F_2$'' carries all the content. Over $\Q$ the rank of
the incidence matrix is $3q-2$ for \emph{every} Latin square, the only
dependencies being that the sums of the three parallel classes all equal the
all-one vector. Reducing modulo $2$ can only lower the rank, and by
Theorem~\ref{thm:moorhouse} below it lowers it by exactly $h(L)$. For $q=8$ the
incidence matrix is $24\times 64$ of rational rank $22$, while its $2$-rank is
$19$ for the I-Ching table, $21$ for the table of $\Z_8$, and $22$ for an
intercalate-free square.

\begin{example}\label{ex:order4}
The smallest instructive case is $q=4$, where there are exactly two Latin squares
up to the natural equivalence, namely the Cayley tables
\[
L_{\mathrm{dy}}=\begin{pmatrix}0&1&2&3\\1&0&3&2\\2&3&0&1\\3&2&1&0\end{pmatrix}
\quad\text{of }\F_2^2,
\qquad
L_{\Z_4}=\begin{pmatrix}0&1&2&3\\1&2&3&0\\2&3&0&1\\3&0&1&2\end{pmatrix}
\quad\text{of }\Z_4 .
\]
The construction is the same for both: impose the $4$ row, $4$ column and $4$
symbol-class checks on the $16$ cells. The first square gives
$\C_{L_{\mathrm{dy}}}=\C_{\mathrm{RCD}}(2)$ of Example~\ref{ex:rcd-m2}. The two codes are compared in Table~\ref{tab:order4}, in which
$h(L)=\dim\operatorname{Hom}(G,\F_2)$ and $I(L)$ is the number of intercalates.
\begin{table}[ht]
\centering
$\begin{array}{c|c|c}
\hline
 & L_{\mathrm{dy}} & L_{\Z_4}\\
\hline
h(L) & 2 & 1\\
\text{rank of the }12\text{ checks} & 8 & 9\\
\C_L & [16,8,4] & [16,7,4]\\
A_4=I(L) & 12 & 4\\
\C_L^{\perp} & [16,8,4] & [16,9,4]\\
\dim\Hull(\C_L) & 6 & 7\\
\hline
\end{array}$
\caption{The two Latin squares of order $4$ and their codes. For $L_{\Z_4}$ one
has $\dim\Hull(\C_L)=\dim\C_L=7$, so $\C_L$ is self-orthogonal.}
\label{tab:order4}
\end{table}
Every difference is accounted for by $h(L)$. Since $\F_2^2$ admits a
two-dimensional space of homomorphisms to $\F_2$ while $\Z_4$ admits only a
one-dimensional one, the checks for $L_{\mathrm{dy}}$ satisfy one more dependency,
the rank drops from $9$ to $8$, and the dimension of the code rises by one. This
is the case $q=4$ of Corollary~\ref{cor:extremal}. The price is paid at the other
end: every nonzero element of $\F_2^2$ is an involution, so $L_{\mathrm{dy}}$ has
the maximum number $q^2(q-1)/4=12$ of intercalates, whereas $\Z_4$ has only the
$4$ coming from its unique element of order two, and by Theorem~\ref{thm:d4}
these intercalates are exactly the minimum weight codewords. Both codes have
$d=4$ because no Latin square of order $4$ is intercalate-free; the contrast
between $d=4$ and $d=6$ first appears at order $8$, as in
Example~\ref{ex:N2order8}.
\end{example}

\subsection{Dimension and Moorhouse's theorem}

The dimension of $\C_L$ is completely determined by a theorem of Moorhouse. Its
statement involves loop homomorphisms, so we first recall what these are, and
then record an equivalent description that does not mention loops at all. Only
the case $p=2$ of the theorem is needed in this paper, and for that case a short
direct proof is given after Corollary~\ref{cor:extremal}.

Normalising $L$ so that its first row and first column are the identity
permutation, the operation $u*v=L(u,v)$ makes the index set $G$ into a
\emph{loop}: there is an identity element and both left and right division are
unique, but associativity is not assumed. A \emph{loop homomorphism}
$\varphi:(G,*)\to(\F_2,+)$ is defined by exactly the same identity as a group
homomorphism, namely
\[
\varphi(u*v)=\varphi(u)+\varphi(v)\qquad (u,v\in G),
\]
associativity being nowhere required for this condition to make sense. We write
$\operatorname{Hom}(G,\F_2)$ for the $\F_2$-space of these maps and put
\[
h(L)=\dim_{\F_2}\operatorname{Hom}(G,\F_2).
\]
When $G$ happens to be a group, loop homomorphisms are precisely group
homomorphisms; this is the case of interest here, since for $G=\F_2^m$ the space
$\operatorname{Hom}(G,\F_2)$ is the space of linear functionals and
$h(L)=m$.

\begin{remark}\label{rem:loop}
Three comments on $h(L)$ are worth making.

\emph{(i) Loops can be avoided.} Unwinding the definition, $h(L)$ is the
dimension of the space of triples $(\alpha,\beta,\gamma)$ of maps $G\to\F_2$ with
\[
\alpha(u)+\beta(v)+\gamma\bigl(L(u,v)\bigr)=0\quad(u,v\in G),
\qquad \alpha(e)=\beta(e)=\gamma(e)=0,
\]
where $e$ is the identity. This is Moorhouse's space $\mathcal V_0$ of
Section~\ref{ss:rankprog}, and in the language of the present paper it is the
space of nontrivial dependencies among the $3q$ parity checks defining $\C_L$:
the four dependencies coming from adding constants are quotiented out by the
normalisation, so the full dependency space has dimension $h(L)+2$. In particular
$h(L)$ is defined directly in terms of the Latin square, with no reference to any
algebraic structure on $G$.

\emph{(ii) Geometric meaning.} A nonzero $\varphi\in\operatorname{Hom}(G,\F_2)$
has kernel a normal subloop of index $2$, and the corresponding halving of the
rows, the columns and the symbols exhibits a subsquare of order $q/2$ inside $L$.
Conversely, if $L$ has a subsquare of order $q/2$, on the rows $U$, the columns
$V$ and the symbols $T$, then $L(u,v)\in T$ exactly when $u\in U$ and $v\in V$ or
$u\notin U$ and $v\notin V$, so the triple
$(\mathbf 1_{G\setminus U},\mathbf 1_{G\setminus V},\mathbf 1_{G\setminus T})$
satisfies the identity of part (i) and $h(L)\ge1$. Thus for a Latin square of
even order $q$,
\[
h(L)\ge 1\iff L\ \text{has a subsquare of order } q/2 .
\]
This is the configuration $a=b=c=q/2$, $z=0$ of Lemma~\ref{lem:wtformula} below,
and it is the starting point of the construction in Theorem~\ref{thm:cex}.

\emph{(iii) Independence of the coordinatisation.} A given Latin square is
coordinatised by many different loops, according to which cell is normalised to
be the identity, and these loops need not be isomorphic. Nevertheless
$\rank_2\mathcal N_3(L)$ depends only on the net, hence only on $L$ up to
isotopy, so Theorem~\ref{thm:moorhouse} shows that $h(L)$ takes the same value for
every loop coordinatising a given Latin square. Thus $h$ is an isotopy invariant
of $L$, even though $\operatorname{Hom}(G,\F_2)$ is defined through a choice of
loop.
\end{remark}

\begin{theorem}[Moorhouse {\cite[Thm.~4.2]{Moorhouse91}}]\label{thm:moorhouse}
Let $G$ be a loop of order $n$ with $3$-net $\mathcal N_3=\mathcal N_3(G)$ and let
$p$ be a prime with $p^e\,\|\,n$. Then
\[
\operatorname{rank}_p\mathcal N_3=3n-2-\dim\operatorname{Hom}(G,\F_p)\ \ge\ 3n-2-e,
\]
with equality on the right if and only if $G$ has a normal subloop $K$ with
$G/K$ elementary abelian of order $p^{e}$. Equivalently
\cite[Thm.~3]{Moorhouse93}, $\dim\operatorname{Hom}(G,\F_p)=s$ where
$p^{s}=[G:K]$ and $K$ is the unique minimal normal subloop of $G$ with
$G/K$ elementary abelian.
\end{theorem}

\begin{corollary}\label{cor:dimCL}
For every Latin square $L$ of order $q$,
\[
\dim\C_L=q^2-3q+2+h(L).
\]
\end{corollary}

\begin{corollary}[Extremality of the I-Ching table]\label{cor:extremal}
Let $q=2^m$. Then for every Latin square $L$ of order $q$,
\[
\dim\C_L\ \le\ q^2-3q+2+m,
\]
and equality holds if and only if $L$ is isotopic to the addition table of the
elementary abelian group $\F_2^m$, i.e.\ if and only if
$\C_L$ is permutation equivalent to $\C_{\mathrm{RCD}}(m)$.
\end{corollary}

\begin{proof}[Proof of Corollaries~\ref{cor:dimCL} and~\ref{cor:extremal}]
Both statements follow from Theorem~\ref{thm:moorhouse} with $p=2$; for
Corollary~\ref{cor:extremal} take $n=q=2^m$ and $e=m$, and note that equality
forces a normal subloop $K$ with $|G/K|=|G|$, hence $G\cong\F_2^m$. Since only
the case $p=2$ is used, we also give a direct argument. The dimension of $\C_L$
depends only on the net (Remark~\ref{rem:net-latin}), so we may normalise $L$ to
a loop $(G,*)$ with identity $e$.

\emph{The rank.} A dependency among the $3q$ checks is a triple of functions
$A,B,C:G\to\F_2$ with
$\sum_uA(u)\mathbf 1_{R_u}+\sum_vB(v)\mathbf 1_{C_v}+\sum_tC(t)\mathbf 1_{T_t}=0$,
that is, with $A(u)+B(v)+C(u*v)=0$ for all $u,v$. The cells $(u,e)$ and $(e,v)$
give $C=A+B(e)$ and $B=A+A(e)+B(e)$, and
substituting these back shows that $\varphi=A+A(e)$ satisfies
$\varphi(u*v)=\varphi(u)+\varphi(v)$. Conversely, for
$\varphi\in\operatorname{Hom}(G,\F_2)$ and $\alpha,\beta\in\F_2$ the triple
$(\varphi+\alpha,\varphi+\beta,\varphi+\alpha+\beta)$ is such a dependency, and
it determines $(\varphi,\alpha,\beta)$, because $\varphi(e)=0$. Thus
$(\varphi,\alpha,\beta)\mapsto(\varphi+\alpha,\varphi+\beta,\varphi+\alpha+\beta)$
is a linear bijection from $\operatorname{Hom}(G,\F_2)\times\F_2^2$ onto the
space of dependencies among the $3q$ checks, which therefore has dimension
$h(L)+2$; whence $\rank_2\mathcal N_3(L)=3q-2-h(L)$ and
$\dim\C_L=q^2-3q+2+h(L)$.

\emph{The bound.} Put $h=h(L)$, let $\varphi_1,\dots,\varphi_h$ be a basis of
$\operatorname{Hom}(G,\F_2)$ and let
$\Phi=(\varphi_1,\dots,\varphi_h):G\to\F_2^h$. Then
$\Phi(u*v)=\Phi(u)+\Phi(v)$ and $\Phi(e)=0$, so $\Phi(G)$ is a subspace of
$\F_2^h$; a linear functional vanishing on it is a linear relation among the
$\varphi_i$, hence zero, and therefore $\Phi$ is onto. For $a\in\F_2^h$ choose
$s_a$ with $\Phi(s_a)=a$. Left multiplication by $s_a$ is a bijection of $G$
with $\Phi(s_a*k)=a+\Phi(k)$, so it maps $K=\Phi^{-1}(0)$ onto $\Phi^{-1}(a)$.
Hence $q=2^{h}\,|K|$; in particular $2^{h(L)}$ divides $q$, and $h(L)\le m$ when
$q=2^m$.

\emph{Equality.} If $q=2^m$ and $h(L)=m$, then $|K|=1$ and $\Phi$ is a bijection
$G\to\F_2^m$ with $\Phi(u*v)=\Phi(u)+\Phi(v)$, so $L$ is isotopic to the addition
table of $\F_2^m$. Conversely that table has $h=m$, and $\dim\C_L$ is an isotopy
invariant.
\end{proof}

\begin{remark}\label{rem:peeters}
For the special case of nets contained in a Desarguesian affine plane, all
possible $2$-ranks of orders $4$, $8$ and $16$ were computed by
Peeters~\cite{Peeters95} and are tabulated in \cite[\S5]{Dougherty96}. The
entries for $k=3$ are $8$, $19$ and $42$ at $n=4$, $8$ and $16$, in agreement
with $\operatorname{rank}_2\mathcal N_3=3q-2-m$ for the dyadic table, which gives
$12-2-2$, $24-2-3$ and $48-2-4$. The entries for $k=1$ and $k=2$, namely $n$ and
$2n-1$, likewise agree with \eqref{eq:rho}.
\end{remark}

Being Desarguesian has a consequence for order $8$ that adds a fourth extremality
statement to the three of Corollary~\ref{cor:extremal},
Theorem~\ref{thm:d4} and Theorem~\ref{thm:dyadicmin}.

\begin{proposition}\label{prop:mols}
Let $L$ be a Latin square of order $8$ belonging to a complete set of seven
mutually orthogonal Latin squares. Then $L$ is isotopic to the addition table of
$\F_2^3$, that is, to the I-Ching table.
\end{proposition}

\begin{proof}
A complete set of $q-1$ mutually orthogonal Latin squares of order $q$ is
equivalent to an affine plane of order $q$, by Remark~\ref{rem:net-latin} with
$k=q-1$. For $q=8$ the projective plane of order $8$ is unique
\cite{HallSwiftWalker}, hence Desarguesian, and so the affine plane is $AG(2,8)$.
The $3$-net of $L$ is a subnet of $AG(2,8)$ and is therefore Desarguesian, so by
the discussion following Definition~\ref{def:net} the square $L$ is isotopic to
the addition table of $\F_2^3$.
\end{proof}

Thus among the $283\,657$ main classes of Latin squares of order $8$, the I-Ching
table is not only the unique maximiser of $\dim\C_L$; it is also the only one that
extends to a plane.

\begin{remark}\label{rem:mols4}
Order $4$ admits an analogue of Proposition~\ref{prop:mols}, and one that
needs no uniqueness theorem for planes. The affine plane $AG(2,4)$ carries the
three mutually orthogonal Latin squares $L_a(x,y)=ax+y$,
$a\in\F_4\setminus\{0\}$, and a permutation of the rows turns each of them into
the addition table of $\F_2^2$. By Example~\ref{ex:order4} there are only two
Latin squares of order $4$ up to equivalence, and the one coordinatised by
$\Z_4$ has no transversal, hence no orthogonal mate. So the dyadic table is the
only square of order $4$ belonging to a complete set of mutually orthogonal
Latin squares, exactly as the I-Ching table is at order $8$.
\end{remark}

\begin{remark}\label{rem:scope}
Corollary~\ref{cor:extremal} is a statement about \emph{all} Latin squares of
order $2^m$, not about any finite list of examples: it is obtained from
Theorem~\ref{thm:moorhouse}, which holds for every loop, by inspecting the case of
equality. For $q=8$ this is worth spelling out, since there are $283\,657$ main
classes of Latin squares of order $8$ \cite{KolesovaLamThiel}, far too many to
examine one at a time. Theorem~\ref{thm:moorhouse} gives $h(L)\le 3$ for every one
of them, so by Corollary~\ref{cor:dimCL}
\[
\dim\C_L\in\{42,43,44,45\}\qquad\text{for every Latin square $L$ of order $8$,}
\]
and $\dim\C_L=45$ occurs exactly for the squares isotopic to the addition table
of $\F_2^3$, that is, for the I-Ching table.
\end{remark}

\subsection{Relation to the rank programme for nets of prime order}
\label{ss:rankprog}

The quantity $h(L)$ has a second description in the language of
Moorhouse~\cite[\S2]{Moorhouse06}, who works with nets of prime order $p$; we use
the same definitions for nets of arbitrary order $n$, over $\F_p$ with $p\mid n$.
For a $k$-net $\mathcal N$ of order $n$ one sets
\[
\mathcal V(\mathcal N)=\Bigl\{(f_1,\dots ,f_k):\ f_i:G\to\F_p,\
\textstyle\sum_i f_i(a_i)=0 \text{ for every point } (a_1,\dots ,a_k)\Bigr\},
\]
and $\mathcal V_0$ for the subspace with $f_1(0)=\dots=f_k(0)=0$; then
$\mathcal V$ is the null space of the incidence matrix and
$\dim\mathcal V=\dim\mathcal V_0+k-1$. For $k=3$ one has
\[
\dim\mathcal V_0=h(L),
\]
so $\mathcal V_0$ is exactly the space of parity-check dependencies of
$\C_L$ modulo the two trivial ones.

For nets of \emph{prime} order the situation is rigid.

\begin{theorem}[Moorhouse {\cite[Thm.~2.3]{Moorhouse06}}]\label{thm:oddp}
Let $\mathcal N$ be a $3$-net of prime order $p$. Then $\dim\mathcal V_0\le 1$,
with equality if and only if $\mathcal N$ is cyclic, i.e.\ coordinatised by
$\Z_p$.
\end{theorem}

Theorem~\ref{thm:oddp} does not apply to the I-Ching setting, where $q=2^m$ is
not prime for $m\ge 2$ (for $m=1$ it gives $h(L)=1$, in agreement with
Example~\ref{ex:order2}); there the correct bound is
$h(L)\le m$ from Theorem~\ref{thm:moorhouse}, and it is attained. The two
situations are nevertheless exact analogues of one another, as follows.

\begin{proposition}\label{prop:dichotomy}
Let $L$ range over the Latin squares of order $n$.
\begin{enumerate}
\item[(i)] If $n=p$ is an odd prime, then $h(L)\le 1$ and equality holds exactly
for the cyclic table $u+v$ over $\Z_p$.
\item[(ii)] If $n=2^m$, then $h(L)\le m$ and equality holds exactly for the
dyadic table $u+v$ over $\F_2^m$, that is, for the I-Ching table.
\end{enumerate}
In both cases the unique maximiser of $h$, equivalently the unique minimiser of
$\operatorname{rank}_2\mathcal N_3(L)$, is the addition table of the elementary
abelian group of the relevant order.
\end{proposition}

\begin{proof}
Part (i) is Theorem~\ref{thm:oddp}; part (ii) is Corollary~\ref{cor:extremal}.
\end{proof}

Moorhouse's conjectures are stated in terms of the increments
\[
\rho_k=\rank_p\mathcal N_k-\rank_p\mathcal N_{k-1}
\]
along a chain $\mathcal N_1\subset\mathcal N_2\subset\mathcal N_3$ of subnets. For
the codes of this paper the chain is the one described in Section~\ref{sec:rc}:
the rows alone give $\mathcal N_1$, the rows and columns give the $2$-net
$\mathcal N_2$ underlying $\C_{\mathrm{RC}}(m)$, and adjoining the symbol classes
of $L$ gives $\mathcal N_3$. Translating our notation into his, the increments are
\begin{equation}\label{eq:rho}
\rho_1=q,\qquad \rho_2=q-1,\qquad \rho_3=q-1-h(L).
\end{equation}
Indeed the $q$ rows are linearly independent, so $\rank_2\mathcal N_1=q$;
$\rank_2\mathcal N_2=2q-1$ by Theorem~\ref{thm:rc-dual}, a value that is the same
for every Latin square since $\mathcal N_2$ does not involve $L$; and
$\rank_2\mathcal N_3=3q-2-h(L)$ by Theorem~\ref{thm:moorhouse}. We claim no
novelty for \eqref{eq:rho}: the computation is implicit in
\cite[Thm.~2(i)]{Moorhouse93}, where the case $k=3$ of the conjecture below is
deduced from Theorem~\ref{thm:moorhouse} in exactly this way. We record it because
it identifies $h(L)$, which by Corollary~\ref{cor:dimCL} governs the dimension of
$\C_L$, as the defect of the last increment from its maximal value $q-1$.

\begin{remark}\label{rem:conj13}
Moorhouse's Main Conjecture~\cite{Moorhouse93} asserts that
$\rho_k\ge n-k+1$ for a $k$-net of order $n$, under the hypothesis that $p$
divides $n$ exactly once; its interest was that it would force every projective
plane of squarefree order, or of order $n\equiv2\bmod4$, to be Desarguesian of
prime order. For $k\le3$ it is a theorem of Moorhouse
\cite[Thm.~2(i)]{Moorhouse93}, and we only recall how the case $k=3$ follows from
Theorem~\ref{thm:moorhouse}: if $p\,\|\,n$ then
$\dim\operatorname{Hom}(G,\F_p)\le1$, so
$\rho_3=n-1-\dim\operatorname{Hom}(G,\F_p)\ge n-2$; for $p=2$ this is
\eqref{eq:rho} with $h(L)\le1$. For $k\ge4$ the conjecture is false in general:
Howard and Myrvold~\cite{HowardMyrvold} found $4$-nets of order $10$, arising
from group divisible designs embedded in a transversal design $TD(4,10)$, with
$\dim\C_2(\mathcal N_4)-\dim\C_2(\mathcal N_3)\le6<7=n-k+1$, although
$2\,\|\,10$; see~\cite[\S\S1--2]{DukesHoward}. These nets do not complete to an
affine plane, since there is no projective plane of order
$10$~\cite{LamThielSwiercz}. We do not prove any new case of the conjecture, nor
of its restriction to nets that complete to an affine plane, which these
examples leave open.

For $m=1$, that is $q=2$, the hypothesis $2\,\|\,q$ holds, and the dyadic table,
which is the affine plane $AG(2,2)$ of Example~\ref{ex:order2}, has $h(L)=1$ and
hence $\rho_3=q-1-h(L)=0=q-2$; it therefore satisfies the bound of the conjecture
with equality, as do the increments $\rho_1=2$ and $\rho_2=1$.
For $q=2^m$ with $m\ge2$ the hypothesis $2\,\|\,q$ fails, since $4\mid q$, so the
conjecture says nothing about these orders; accordingly the bound
$\rho_3\ge q-2$ need not hold, and indeed the I-Ching table has $h(L)=m$ and
hence $\rho_3=q-1-m$, which for $q=8$ gives $\rho_3=4<6$. This is not a
counterexample, only an illustration that the hypothesis $p\,\|\,n$ cannot be
dropped. Table~\ref{tab:order8} lists $\rho_3=7,6,5,5,5,4$ for the six Latin
squares of order $8$ considered there.

The drop is nevertheless not arbitrary. The $3$-net of $\F_2^m$ is a translation
net with abelian translation group $G\times G$, so
\cite[Thm.~4]{Moorhouse93} applies and gives
$\rho_3\ge\dim_{\F_2}\mathcal A^{2}$, where $\mathcal A$ is the augmentation ideal
of the group algebra $\F_2[G]$. For $G=\F_2^m$ one has
$\F_2[G]\cong\F_2[y_1,\dots,y_m]/(y_1^2,\dots,y_m^2)$ with
$\mathcal A=(y_1,\dots,y_m)$, so $\dim\mathcal A^{2}=2^m-m-1=q-m-1$. Comparing
with \eqref{eq:rho}, the I-Ching table attains Moorhouse's translation-net bound
with equality.
\end{remark}

In view of the counterexamples of Howard and Myrvold, which do not lie in any
affine plane, Steven Dougherty (personal communication) restricted the conjecture as follows:

\medskip

{\bf{Conjecture (S. Dougherty)}}
 \emph{If $p\,\|\,n$ and
the $k$-net $\mathcal N_k$ of order $n$ completes to an affine plane, then
$\rho_k\ge n-k+1$ for every $(k-1)$-subnet $\mathcal N_{k-1}$.}

\medskip

\begin{remark}\label{rem:conj-restricted}
This restricted
statement is weaker than the original one. Two observations given below show how much
weaker.

\emph{(i) It is an equality statement.} Let $\pi$ be an affine plane of order $n$
with $p\,\|\,n$, and let $\mathcal N_1\subset\dots\subset\mathcal N_{n+1}=\pi$ be
obtained by adjoining its parallel classes in any order, with
$\rank_p\mathcal N_0=0$. When $p\,\|\,n$ the $p$-rank of a projective plane of
order $n$ is $(n^2+n+2)/2$, and that of the affine plane $\pi$ is one less,
$n(n+1)/2$ (see~\cite[Ch.~6]{AssmusKey}). Hence
\[
\sum_{k=1}^{n+1}\rho_k=\rank_p\pi=\frac{n(n+1)}2=\sum_{k=1}^{n+1}(n-k+1),
\]
so the inequalities $\rho_k\ge n-k+1$ hold for all $k$ if and only if
$\rho_k=n-k+1$ for all $k$. The restricted conjecture therefore asserts that
every plane of order $n$ with $p\,\|\,n$ has, for every ordering of its parallel
classes, the same rank increments $n,n-1,\dots,1,0$ as $AG(2,p)$. This is
consistent with the general facts $\rho_n=1$ and $\rho_{n+1}=0$ for planes
\cite[Cor.~2.2, Thm.~2.2]{DoughertyThesis}.

\emph{(ii) It is essentially the intended consequence.} If every plane of order
$n$ with $p\,\|\,n$ is Desarguesian of prime order, then every net that completes
to such a plane is a subnet of $AG(2,p)$, and these satisfy the bound with
equality \cite[Thm.~1 and the remark following it]{Moorhouse93}. Conversely, the
consequences for planes recalled in Remark~\ref{rem:conj13} concern a single
hypothetical plane, and insofar as their derivation in~\cite{Moorhouse91} uses
the inequality only for the subnets of that plane, they follow equally from the
restricted statement. Thus the restricted conjecture is a reformulation of the
statement that planes of order $n$ with $p\,\|\,n$ are Desarguesian of prime
order, rather than a stronger tool for proving it. It also cannot be tested by
computation, since the only known planes with $p\,\|\,n$ are the planes
$AG(2,p)$, which satisfy it. Intermediate hypotheses, such as requiring
$\mathcal N_k$ to have a transversal or to extend to a $(k+1)$-net, retain the
local character of the original conjecture and could be tested against the
$4$-nets of~\cite{HowardMyrvold}.
\end{remark}

The contrast is worth stating explicitly because it shows that the two extremes
are of opposite character as \emph{codes}. In the odd prime case the extremal
table is cyclic and $\Z_p$ has no involutions, so the corresponding code
has no intercalate coming from a translation; in the case $q=2^m$ every nonzero
$a\in\F_2^m$ is an involution and each one produces intercalates in
abundance, which by Theorem~\ref{thm:d4} below forces the minimum distance down
to $4$. The I-Ching table therefore maximises the dimension and minimises the
distance simultaneously.

\subsection{Minimum distance and intercalates}

Recall from Section~\ref{sec:nets-prelim} that an intercalate of $L$ is a
$2\times 2$ Latin subsquare and that $I(L)$ denotes the number of intercalates
of $L$.

\begin{theorem}\label{thm:d4}
Let $L$ be a Latin square of order $q\ge 3$. Then $d(\C_L)=4$ if and only
if $L$ possesses an intercalate, and in that case the number of minimum weight
codewords is
\[
A_4(\C_L)=I(L).
\]
If $L$ has no intercalate, then $d(\C_L)\ge 6$.
\end{theorem}

\begin{proof}
The row and column checks already exclude weights $1,2,3$, so $d\ge 4$.
A codeword of weight $4$ has even intersection with every row and every column,
hence its support is a rectangle $\{(u,v),(u,v'),(u',v),(u',v')\}$ with
$u\neq u'$, $v\neq v'$. Evenness on every symbol class means that the four
symbols $L(u,v),L(u,v'),L(u',v),L(u',v')$ pair off. Since $L(u,v)\neq L(u,v')$
(same row) and $L(u,v)\neq L(u',v)$ (same column), the only possible pairing is
$L(u,v)=L(u',v')$ and $L(u,v')=L(u',v)$, i.e.\ the rectangle is an intercalate.
Conversely every intercalate gives such a codeword, and the correspondence is
bijective.
\end{proof}

\begin{corollary}\label{cor:iching-d4}
For $G=\F_2^m$ and $L(u,v)=u+v$ with $q=2^m$ one has
\[
A_4(\C_{\mathrm{RCD}}(m))=I(L)=\frac{q^2(q-1)}{4},
\]
so $\C_{\mathrm{RCD}}(m)$ has $d=4$ for all $m\ge 1$.
\end{corollary}

\begin{proof}
An intercalate on rows $u,u'$ and columns $v,v'$ requires $u+v=u'+v'$, i.e.\
$u+u'=v+v'=:a\neq 0$. For each of the $q-1$ choices of $a$ there are $q/2$
unordered row pairs $\{u,u+a\}$ and $q/2$ unordered column pairs $\{v,v+a\}$,
giving $(q-1)q^2/4$ intercalates. For $q=8$ this is $112$, in agreement with
Table~\ref{tab:order8}.
\end{proof}

The value $d=4$ itself is shared by every Latin square that has an
intercalate; what singles out the dyadic table is the number of minimum weight
words.

\begin{proposition}\label{prop:Imax}
Let $L$ be a Latin square of order $q$. Then
\[
A_4(\C_L)=I(L)\le\frac{q^2(q-1)}{4},
\]
and equality holds if and only if $q=2^m$ and $L$ is isotopic to the addition
table of $\F_2^m$, that is, to the I-Ching table when $m=3$.
\end{proposition}

\begin{proof}
Fix two rows $u\ne u'$ and a column $v$. If an intercalate uses rows $u,u'$ and
column $v$, its second column $v'$ is the unique column with
$L(u,v')=L(u',v)$; so the pair $\{u,u'\}$ together with $v$ lies in at most one
intercalate. Each intercalate on the rows $\{u,u'\}$ uses two columns, hence
there are at most $q/2$ intercalates on the rows $\{u,u'\}$, and summing over the
$\binom q2$ pairs of rows gives $I(L)\le\binom q2\frac q2=q^2(q-1)/4$.

Equality holds if and only if, for every pair of rows $u\ne u'$, the permutation
$\pi_{u,u'}$ of the columns defined by $L(u,\pi_{u,u'}(v))=L(u',v)$ is a
fixed-point-free involution. Normalise $L$ so that its first row and first column
are the identity, so that $L(u,v)=u*v$ for a loop $(G,*)$ with identity $e$, and
write $\lambda_u(v)=u*v$. Then $\pi_{u,u'}=\lambda_u^{-1}\lambda_{u'}$. Taking
$u=e$, every $\lambda_{u'}$ is an involution; then
$\pi_{u,u'}=\lambda_u\lambda_{u'}$ is an involution as well, which means that
$\lambda_u$ and $\lambda_{u'}$ commute. Hence the group
$M=\langle\lambda_u:u\in G\rangle$ is an elementary abelian $2$-group acting
transitively on $G$, since $\lambda_u(e)=u$. A transitive abelian permutation
group is regular, so $|M|=q$, and the $q$ distinct elements $\lambda_u$ exhaust
$M$. Consequently $\lambda_u\lambda_w=\lambda_{x}$ with
$x=\lambda_u\lambda_w(e)=u*w$, that is $u*(w*v)=(u*w)*v$ for all $u,w,v$. So
$(G,*)$ is a group isomorphic to $M\cong\F_2^m$, and $L$ is isotopic to its
addition table. The converse is Corollary~\ref{cor:iching-d4}.
\end{proof}

At the opposite extreme, a Latin square with no intercalate is said to have
property $N_2$. Such squares exist for every order except $2$ and $4$
\cite{KotzigLindnerRosa,McKayWanless}. By Theorem~\ref{thm:d4} and
Corollary~\ref{cor:dimCL} they give codes of length $q^2$, dimension
$(q-1)(q-2)$ and minimum distance at least $6$.

\begin{example}\label{ex:N2order8}
The $N_2$ Latin square of order $8$
\[
L_{N_2}=\begin{pmatrix}
4&2&7&3&0&1&6&5\\
5&0&2&7&4&6&3&1\\
0&1&5&6&7&3&4&2\\
2&3&6&0&5&4&1&7\\
3&6&4&5&1&2&7&0\\
1&5&3&4&2&7&0&6\\
7&4&0&1&6&5&2&3\\
6&7&1&2&3&0&5&4
\end{pmatrix}
\]
has $I(L_{N_2})=0$ and $h(L_{N_2})=0$. The associated code is
$\mathcal C_{L_{N_2}}=[64,42,6]$ with $A_6=296$, and its dual is $[64,22,8]$.
\end{example}

\subsection{The minimum weight of the net code}
\label{ss:dualmin}

We now determine $d(\C_L^{\perp})$, that is, the minimum weight of the
binary net code $\C_2(\mathcal N_3(L))$. Every line has weight $q$, so
$d(\C_L^{\perp})\le q$ always. It turns out that equality can fail badly
for general $L$, but holds, with a complete description of the minimum weight
words, in the I-Ching case. The latter completes the determination of
$\operatorname{Aut}(\C_{\mathrm{RCD}}(m))$ begun in Section~\ref{sec-auto}.

Every codeword of $\C_L^{\perp}$ is of the form
\[
F(u,v)=A(u)+B(v)+C\bigl(L(u,v)\bigr),\qquad A,B,C:G\to\F_2 .
\]
Write $A_1=A^{-1}(1)$, $B_1=B^{-1}(1)$, $C_1=C^{-1}(1)$, put
$a=|A_1|$, $b=|B_1|$, $c=|C_1|$, and let
\[
z=\#\bigl\{(u,v)\in A_1\times B_1\ :\ L(u,v)\in C_1\bigr\}.
\]

\begin{remark}\label{rem:ABCrep}
No condition is imposed on $A$, $B$ and $C$: the triple $(A,B,C)$ is the vector
of coefficients of $F$ in terms of the $3q$ line vectors. The parametrisation
$(A,B,C)\mapsto F$ is surjective but not injective; its kernel is the
dependency space of the lines, of dimension $h(L)+2$ by the proof of
Theorem~\ref{thm:hullvsH}. Consequently $a$, $b$, $c$ and $z$ are attached to a
chosen representative rather than to $F$ itself. This does no harm below.
Lemma~\ref{lem:wtformula} is an identity valid for every representative, and
the only place where the individual values matter modulo $2$ is
Lemma~\ref{lem:hull-parity}, whose criterion is representative-independent: the
parities of $a,b,c$ are additive in $(A,B,C)$, and by the proof of
Theorem~\ref{thm:hullvsH} every element of the kernel has its three parities
equal.
\end{remark}

\begin{lemma}\label{lem:wtformula}
With the notation above,
\[
\operatorname{wt}(F)=q(a+b+c)-2(ab+bc+ca)+4z .
\]
\end{lemma}

\begin{proof}
Regard the $3$-net as the set of $q^2$ triples $(u,v,t)$ with $t=L(u,v)$, and
classify each triple by the pattern $\bigl(A(u),B(v),C(t)\bigr)\in\F_2^3$,
writing $n_{\alpha\beta\gamma}$ for the number of triples with that pattern. Then
$\operatorname{wt}(F)=n_{100}+n_{010}+n_{001}+n_{111}$. Because each pair
$(u,v)$ determines a unique triple, and likewise for $(u,t)$ and $(v,t)$, we have
$n_{110}+n_{111}=ab$, $n_{101}+n_{111}=ac$, $n_{011}+n_{111}=bc$, together with
$n_{100}+n_{110}+n_{101}+n_{111}=qa$ and its two analogues. Setting
$z=n_{111}$ and eliminating gives
$n_{100}=qa-ab-ac+z$ and its analogues, whence the stated formula.
\end{proof}

\begin{lemma}\label{lem:wt4}
Let $F\in\C_L^{\perp}$ be nonzero with $\operatorname{wt}(F)<q$. Then every line
of $\mathcal N_3(L)$ meets $\operatorname{supp}(F)$ in an even number of points,
so that $\operatorname{supp}(F)\in\C_L$; in particular $\operatorname{wt}(F)$ is
even and at least $4$. If moreover $\operatorname{wt}(F)=4$, then
$\operatorname{supp}(F)$ is an intercalate of $L$.
\end{lemma}

\begin{proof}
Let $S=\operatorname{supp}(F)$. Since $q$ is even, summing $F$ along a row gives
$\sum_{v}F(u,v)=\sum_v B(v)+\sum_t C(t)$, which does not depend on $u$; as
$|S|<q$ some row misses $S$, so every row meets $S$ in an even number of points,
and similarly for columns and symbol classes. Hence $S\in\C_L$ and
$|S|\ge d(\C_L)\ge 4$. If $|S|=4$ then $S$ occupies two rows and two columns, two
points each, and the four symbols pair off; as in the proof of
Theorem~\ref{thm:d4} this forces $S$ to be an intercalate.
\end{proof}

For even $q\ge4$, Lemma~\ref{lem:wt4} shows that $\C_L^{\perp}$ has no nonzero
word of weight less than $4$: such a word would have weight less than $q$, hence
would be even of weight at least $4$. (For $q=2$ this fails: there
$\C_L^{\perp}=[4,3,2]$, see Example~\ref{ex:order2}.) Hence
$d(\C_L^{\perp})\ge 4$ for every even $q\ge4$, and for $q\ge 6$ we have
$d(\C_L^{\perp})=4$ if and only if some intercalate of $L$ lies in the
$\F_2$-span of the lines.

\begin{remark}\label{rem:q4}
The hypothesis $\operatorname{wt}(F)<q$ in Lemma~\ref{lem:wt4} is essential, and
the case $q=4$ is genuinely exceptional because there the lines themselves have
weight $4$. For $L$ the Cayley table of $\Z_4$ the code $\C_L^{\perp}$ is
$[16,9,4]$ with $28$ words of weight $4$: the $12$ lines, the $4$ intercalates of
$L$, and $12$ further words which meet some line in an odd number of points, for
instance $\{(0,1),(1,3),(2,1),(3,3)\}$. For the dyadic table on $\F_2^2$ the code
$\C_L^{\perp}$ is $[16,8,4]$ and the $12$ words of weight $4$ are exactly the
lines, in accordance with Theorem~\ref{thm:dyadicmin}.
\end{remark}

Note the contrast with Theorem~\ref{thm:d4}: an intercalate always gives a
codeword of $\C_L$, whereas it gives a codeword of $\C_L^{\perp}$
only for special $L$. When both happen the intercalate lies in
$\Hull(\C_L)$.

\begin{theorem}\label{thm:cex}
Let $q=2^m$ with $m\ge 3$. There exists a Latin square $L^{*}$ of order $q$ with
\[
d\bigl(\mathcal C_{L^{*}}^{\perp}\bigr)=4 .
\]
In particular the minimum weight of a binary net code is not bounded below by
the order of the net.
\end{theorem}

\begin{proof}
Let $L(u,v)=u+v$ on $G=\F_2^m$, let $K<G$ be a subgroup of index $2$ and
let $a\in G\setminus K$. The block $K\times K$ is a subsquare on the symbol set
$K$. The four cells $(0,0),(0,a),(a,0),(a,a)$ form an intercalate, since
$0+0=a+a$ and $0+a=a+0$. Let $L^{*}$ be obtained from $L$ by swapping this
intercalate, that is by setting
$L^{*}(0,0)=L^{*}(a,a)=a$ and $L^{*}(0,a)=L^{*}(a,0)=0$, leaving all other cells
unchanged; an intercalate swap preserves the Latin property.

Take $A_1=B_1=K$ and $C_1=G\setminus K$. Then $a=b=c=q/2$, and the only cell of
$K\times K$ whose symbol lies in $C_1$ is $(0,0)$, so $z=1$. Lemma~\ref{lem:wtformula}
gives
\[
\operatorname{wt}(F)=q\cdot\tfrac{3q}{2}-2\cdot 3\cdot\tfrac{q^2}{4}+4
=\tfrac{3q^2}{2}-\tfrac{3q^2}{2}+4=4 .
\]
Since $d(\C_{L^{*}}^{\perp})\ge 4$ for every even $q\ge4$, the weight cannot be
smaller.
\end{proof}

Explicit computation confirms $d(\mathcal C_{L^{*}}^{\perp})=4$ for
$q=8,16,32$, the unique minimum weight word being the swapped intercalate; the
$2$-ranks are $20$, $43$ and $90$ respectively. The phenomenon is nevertheless
rare: an exact search over $60$ random Latin squares of order $8$, generated
with a fixed seed, produced $d(\C_L^{\perp})=8$ in every case. Theorem~\ref{thm:cex} shows that the
hypothesis of Theorem~\ref{thm:aut-conditional} cannot be verified by a general argument valid for
all Latin squares. For the I-Ching table itself, however, it holds.

\begin{theorem}\label{thm:dyadicmin}
Let $q=2^m\ge 4$ and let $L(u,v)=u+v$ on $\F_2^m$, so that
$\C_L=\C_{\mathrm{RCD}}(m)$. Then
\[
d\bigl(\C_{\mathrm{RCD}}(m)^{\perp}\bigr)=q,
\]
and the minimum weight codewords are precisely the $3q$ incidence vectors
$\mathbf 1_{R_u},\mathbf 1_{C_v},\mathbf 1_{D_t}$.
\end{theorem}

Before the proof we record the elementary identities that will be used. They are
the standard Walsh, or $\pm1$, encoding of a Boolean function, and the argument
below is the characteristic-two counterpart of the exponential sum method that
Moorhouse~\cite[\S6]{Moorhouse06} applies to nets of prime order.

\begin{lemma}\label{lem:walsh}
Let $G=\F_2^m$ and $q=|G|=2^m$. For $\mathsf F:G\to\{\pm1\}$ define
$\widehat{\mathsf F}:G\to\Z$ by
$\widehat{\mathsf F}(s)=\sum_{u\in G}\mathsf F(u)(-1)^{\langle s,u\rangle}$, where
$\langle s,u\rangle=\sum_i s_iu_i\in\F_2$.
Let $A,B,C:G\to\F_2$, let $\mathsf F=(-1)^A$, $\mathsf G=(-1)^B$, $\mathsf H=(-1)^C$,
let $F(u,v)=A(u)+B(v)+C(u+v)$ (the $\F_2$-valued word on $G\times G$ of
Section~\ref{ss:dualmin}, not to be confused with the $\pm1$-valued function
$\mathsf F$ on $G$; $\operatorname{wt}(F)$ is its Hamming weight) and set
$T=\sum_{u,v\in G}\mathsf F(u)\mathsf G(v)\mathsf H(u+v)$. Then
\begin{enumerate}
\item[(i)] $\operatorname{wt}(F)=\tfrac12(q^2-T)$;
\item[(ii)] $\displaystyle T=\frac1q\sum_{s\in G}\widehat{\mathsf F}(s)\widehat{\mathsf G}(s)\widehat{\mathsf H}(s)$;
\item[(iii)] $\displaystyle\sum_{s\in G}\widehat{\mathsf F}(s)^2=q^2$, and likewise for $\mathsf G$ and $\mathsf H$;
\item[(iv)] each $\widehat{\mathsf F}(s)$ is an even integer with
$|\widehat{\mathsf F}(s)|\le q$, and $|\widehat{\mathsf F}(s)|=q$ holds if and only if
$\mathsf F=\pm(-1)^{\langle s,\cdot\rangle}$.
\end{enumerate}
\end{lemma}

\begin{proof}
(i) The summand of $T$ is $(-1)^{F(u,v)}$, so
$T=(q^2-\operatorname{wt}(F))-\operatorname{wt}(F)$.
(ii) Substitute the Fourier inversion formula
$\mathsf H(t)=\frac1q\sum_{s}\widehat{\mathsf H}(s)(-1)^{\langle s,t\rangle}$ with
$t=u+v$ and use
$(-1)^{\langle s,u+v\rangle}=(-1)^{\langle s,u\rangle}(-1)^{\langle s,v\rangle}$
to separate the sum over $u$ from the sum over $v$.
(iii) is Parseval's identity for $G$.
(iv) $\widehat{\mathsf F}(s)$ is a sum of $q$ terms $\pm1$, so it is congruent to
$q$ modulo $2$, hence even, and $|\widehat{\mathsf F}(s)|\le q$ with equality
exactly when all terms $\mathsf F(u)(-1)^{\langle s,u\rangle}$ agree.
\end{proof}

\begin{proof}[Proof of Theorem~\ref{thm:dyadicmin}]
Every codeword of $\C_{\mathrm{RCD}}(m)^\perp$ has the form
$F(u,v)=A(u)+B(v)+C(u+v)$, and we keep the notation of Lemma~\ref{lem:walsh}. By
part (i) it suffices to bound $T$ from above: $\operatorname{wt}(F)\ge q$ is
equivalent to $T\le q(q-2)$.

\emph{Step 1: not all of $\mathsf F,\mathsf G,\mathsf H$ are $\pm$ characters.}
Say $\mathsf H$ is not, so $\max_s|\widehat{\mathsf H}(s)|\le q-2$ by
Lemma~\ref{lem:walsh}(iv). Then by (ii), Cauchy--Schwarz and (iii),
\[
|T|\le\frac1q\max_s|\widehat{\mathsf H}(s)|\sum_s|\widehat{\mathsf F}(s)\widehat{\mathsf G}(s)|
\le\frac{q-2}{q}\Bigl(\sum_s\widehat{\mathsf F}(s)^2\Bigr)^{1/2}
\Bigl(\sum_s\widehat{\mathsf G}(s)^2\Bigr)^{1/2}=q(q-2),
\]
so $\operatorname{wt}(F)\ge\frac12(q^2-q(q-2))=q$. The expression (ii) for $T$ is
symmetric in $\mathsf F,\mathsf G,\mathsf H$, so the same bound holds whenever any one
of the three fails to be $\pm$ a character.

\emph{Step 2: all three are $\pm$ characters.} Write
$\mathsf F=\varepsilon_1(-1)^{\langle s_1,\cdot\rangle}$ and similarly for
$\mathsf G,\mathsf H$ with $s_2,s_3$. Then $\widehat{\mathsf F}=\varepsilon_1q\delta_{s_1}$
and so on, so the sum in (ii) has at most one nonzero term: $T=0$ unless
$s_1=s_2=s_3$, in which case $T=\varepsilon_1\varepsilon_2\varepsilon_3q^2$. Hence
$\operatorname{wt}(F)\in\{0,q^2/2,q^2\}$, and every nonzero value exceeds $q$ for
$q\ge4$. Together with Step 1 this proves $d(\C_{\mathrm{RCD}}(m)^\perp)=q$, the
value $q$ being attained by any line.

\emph{Step 3: the minimum weight words.} Let $\operatorname{wt}(F)=q$, that is
$T=q(q-2)$, and suppose first that none of $\mathsf F,\mathsf G,\mathsf H$ is $\pm$ a
character. Equality throughout the chain in Step 1 forces, first, equality in
Cauchy--Schwarz, so that $|\widehat{\mathsf F}(s)|=\lambda|\widehat{\mathsf G}(s)|$
for all $s$, and $\lambda=1$ by (iii); and second,
$|\widehat{\mathsf H}(s)|=q-2$ for every $s$ in
$S=\{s:\widehat{\mathsf F}(s)\ne0\}=\{s:\widehat{\mathsf G}(s)\ne0\}$. By (iii)
applied to $\mathsf H$ this gives $|S|(q-2)^2\le q^2$, and for $q\ge8$ we have
$2(q-2)^2>q^2$, so $|S|=1$. But then (iii) applied to $\mathsf F$ gives
$|\widehat{\mathsf F}(s)|=q$ for the unique $s\in S$, so $\mathsf F$ is $\pm$ a
character after all, a contradiction. Hence for $q\ge8$ at least one of the three is $\pm$ a
character, say $\widehat{\mathsf F}=\varepsilon q\delta_{s_0}$, and then (ii) gives
$T=\varepsilon\widehat{\mathsf G}(s_0)\widehat{\mathsf H}(s_0)$. Since both factors are
even and bounded by $q$ in absolute value, $|T|=q(q-2)$ forces
$\{|\widehat{\mathsf G}(s_0)|,|\widehat{\mathsf H}(s_0)|\}=\{q,q-2\}$.

If $s_0=0$, then $\mathsf F$ is constant and one of $\mathsf G,\mathsf H$ is constant as
well, while the remaining function takes one value once and the other $q-1$
times; that is, two of $A,B,C$ are constant and the third is the indicator of a
single element or of its complement. In either case $F$ is the incidence vector
of a line. If $s_0\ne0$, write $\ell(x)=\langle s_0,x\rangle$. Then $\mathsf F$
and one of $\mathsf G,\mathsf H$ are $\pm$ characters at $s_0$, so the
corresponding two of $A,B,C$ are of the form $\ell+\text{const}$, and the third
differs from a function $\ell+\text{const}$ in exactly one point. By the proof of
Lemma~\ref{lem:binary-rcd-rank} the dependencies are exactly the triples
$(\ell'+\alpha,\ell'+\beta,\ell'+\alpha+\beta)$ with $\ell'$ linear and
$\alpha,\beta\in\F_2$; adding the one with $\ell'=\ell$ and suitable
$\alpha,\beta$ does not change $F$ and makes the two character components
constant, which reduces this to the case $s_0=0$. (Note that
$(\mathbf 1_{\ker s_0},\mathbf 1_{\ker s_0},\mathbf 1_{\ker s_0})=(\ell+1,\ell+1,\ell+1)$
is \emph{not} a dependency: it represents the all-one vector.)

It remains to show that for $q=4$, too, one of the three functions is $\pm$ a
character; the rest of the argument then applies unchanged. Recall that we are
considering a word with $\operatorname{wt}(F)=q$, that is, with $T=q(q-2)=8$.
Suppose that none of the three functions is $\pm$ a character. By
Lemma~\ref{lem:walsh}(iv) and (iii) all four values
$\widehat{\mathsf F}(s)$ are $\pm2$, and likewise for $\mathsf G$ and
$\mathsf H$, so every term of the sum in (ii) is $\pm8$, and $T=8$ forces
$\widehat{\mathsf F}(s)\widehat{\mathsf G}(s)\widehat{\mathsf H}(s)=8$ for all
$s$. But $\sum_s\widehat{\mathsf F}(s)=4\,\mathsf F(0)=\pm4$, by Fourier
inversion at $0$, is a sum of four terms $\pm2$, so an odd number of the $\widehat{\mathsf F}(s)$ are negative,
and the same holds for $\mathsf G$ and $\mathsf H$; hence
$\prod_s\widehat{\mathsf F}(s)\widehat{\mathsf G}(s)\widehat{\mathsf H}(s)<0$,
a contradiction.
\end{proof}

Theorem~\ref{thm:dyadicmin} can also be derived from a classical result.
Identifying $G$ with $\F_q$, the net $\mathcal N_3$ is a subnet of $AG(2,q)$,
so
\[
\C_{\mathrm{RCD}}(m)^\perp=\C_2(\mathcal N_3)\ \subseteq\ \C_2\bigl(AG(2,q)\bigr)
\ \subseteq\ B_{q-1}(2,q)\ \subseteq\ C_{q-1}(2,q),
\]
where, in the notation of~\cite{DelsarteGoethalsMacWilliams}, $C_{q-1}(2,q)$ is
the generalized Reed--Muller code of order $q-1$ and length $q^2$ over $\F_q$
and $B_{q-1}(2,q)$ is its binary subfield subcode; the second inclusion holds
because $C_{q-1}(2,q)$ contains the lines of
$AG(2,q)$~\cite[Thm.~2.6.1]{DelsarteGoethalsMacWilliams}. The minimum weight
of $C_{q-1}(2,q)$ is $q$, and its minimum weight words are the scalar multiples
of the lines of
$AG(2,q)$~\cite[Thms.~2.6.2 and~2.6.3]{DelsarteGoethalsMacWilliams}; see
also~\cite[Sect.~5.1]{DelsarteGoethalsMacWilliams}.
Hence every nonzero word of $\C_{\mathrm{RCD}}(m)^\perp$ has weight at least
$q$, and every word of weight $q$ is a line of $AG(2,q)$.
A line $\ell$ of $AG(2,q)$ outside the three
parallel classes does not lie in $\C_{\mathrm{RCD}}(m)^\perp$: for a point
$(u,v)$ of $\ell$ and $a\ne0$, the intercalate
$\{(u,v),(u+a,v),(u,v+a),(u+a,v+a)\}\in\C_{\mathrm{RCD}}(m)$ meets $\ell$ only
in $(u,v)$, since each of its other three points is joined to $(u,v)$ by a
column, a row or a dyadic diagonal. The proof given above is self-contained,
and its method is the one that yields Theorem~\ref{thm:hull-dyadic}, which is
not covered by the classical result.

\begin{corollary}\label{cor:aut}
For all $m\ge 2$,
\[
\operatorname{Aut}\bigl(\C_{\mathrm{RCD}}(m)\bigr)\cong G^{2}\rtimes\bigl(\mathrm{GL}(m,2)\times S_3\bigr),
\qquad
\bigl|\operatorname{Aut}(\C_{\mathrm{RCD}}(m))\bigr|=6\cdot 2^{2m}\prod_{i=0}^{m-1}(2^m-2^i).
\]
In particular $|\operatorname{Aut}(\C_{\mathrm{RCD}}(3))|=64\,512$ for the ordinary
$8\times8$ I-Ching table.
\end{corollary}

\begin{proof}
Theorem~\ref{thm:dyadicmin} verifies the hypothesis of Theorem~\ref{thm:aut-conditional}, namely that
the minimum weight words of $\C_{\mathrm{RCD}}(m)^{\perp}$ are exactly the
incidence vectors of the rows, columns and dyadic diagonals. The conclusion is
then Theorem~\ref{thm:aut-conditional}.
\end{proof}

\subsection{Hull dimension}

The following result holds for an arbitrary Latin square of even order and
does not seem to have been recorded in the net-code literature, which
concentrates on the rank alone.

\begin{theorem}\label{thm:hullL}
Let $L$ be a Latin square of even order $q$. Then
\[
\dim\Hull(\C_L)=\operatorname{rank}_2\mathcal N_3(L)-2
=3q-4-h(L).
\]
\end{theorem}

\begin{proof}
Let $H$ be a full-rank parity-check matrix of $\C_L$, so that the rows of
$H$ form a basis of $\C_L^{\perp}=\C_2(\mathcal N_3(L))$, and recall
that $\dim\Hull(\C_L)=\dim\C_L^{\perp}-\operatorname{rank}(HH^{T})$.
It suffices to compute the rank of the Gram form on the spanning set of $3q$
lines. Two lines of the same parallel class are disjoint, and a line has
$q\equiv 0 \pmod 2$ points, so all inner products within a parallel class vanish
over $\F_2$. Two lines from different parallel classes meet in exactly one
point, so their inner product is $1$. Hence the Gram matrix of the $3q$ lines is
\[
\bigl(J_3-I_3\bigr)\otimes J_q ,
\]
whose rank over $\F_2$ is $\operatorname{rank}(J_3-I_3)\cdot\operatorname{rank}(J_q)=2\cdot 1=2$.
Therefore $\operatorname{rank}(HH^{T})=2$ and the claim follows from
Theorem~\ref{thm:moorhouse}.
\end{proof}

\begin{remark}\label{rem:knets}
The Gram matrix argument is not special to $k=3$. For a $k$-net of even order
$n$ the Gram matrix of the lines is $(J_k-I_k)\otimes J_n$, of rank $k$ over
$\F_2$ when $k$ is even and $k-1$ when $k$ is odd.
\end{remark}

Beyond its dimension, the hull can be described explicitly.

\begin{lemma}\label{lem:hull-parity}
Let $L$ be a Latin square of even order $q$ and let
$F(u,v)=A(u)+B(v)+C(L(u,v))$ be a codeword of $\C_L^{\perp}$ written in terms of
some representative $(A,B,C)$ as in Remark~\ref{rem:ABCrep}, with
$a=|A^{-1}(1)|$, $b=|B^{-1}(1)|$, $c=|C^{-1}(1)|$. Then
\[
F\in\Hull(\C_L)\iff a\equiv b\equiv c \pmod 2 .
\]
\end{lemma}

\begin{proof}
Since $\Hull(\C_L)=\C_L\cap\C_L^{\perp}$, we must say when $F$ satisfies the
parity conditions defining $\C_L$. Summing $F$ along the row $R_u$ gives
$\sum_{v}F(u,v)=qA(u)+\sum_{v}B(v)+\sum_{t}C(t)\equiv b+c\pmod 2$, because $q$ is
even and $v\mapsto L(u,v)$ is a bijection. Likewise the sum along $C_v$ is
$\equiv a+c$ and the sum along $T_t$ is $\equiv a+b$. All three vanish precisely
when $a\equiv b\equiv c\pmod 2$. The criterion does not depend on which
representative $(A,B,C)$ of $F$ is used, by Remark~\ref{rem:ABCrep}.
\end{proof}

\begin{proposition}\label{prop:hull-dist}
Let $L$ be a Latin square of even order $q\ge 4$. Then
\[
\max\bigl\{d(\C_L),\,d(\C_L^{\perp})\bigr\}\ \le\ d\bigl(\Hull(\C_L)\bigr)\ \le\ \min\{2q,\,3q-6\},
\]
the upper bound being attained by the sum of two parallel lines and by
$\mathbf 1_{R_u}+\mathbf 1_{C_v}+\mathbf 1_{T_t}$ with the three lines not
concurrent. Moreover, if $q\ge6$, then $d(\Hull(\C_L))=4$ if and only if
$d(\C_L^{\perp})=4$, that is, if and only if some intercalate of $L$ lies in the
$\F_2$-span of the lines.
\end{proposition}

The restriction $q\ge6$ in the last assertion is necessary: for $q=4$ the lines
themselves have weight $4$, so $d(\C_L^{\perp})=4$ always, while the dyadic table
of order $4$ has $d(\Hull(\C_L))=6$ (Theorem~\ref{thm:hull-dyadic}).

\begin{proof}
The lower bound holds because $\Hull(\C_L)$ is contained in both $\C_L$ and
$\C_L^{\perp}$. For the upper bound, take $(a,b,c)=(2,0,0)$ in
Lemma~\ref{lem:hull-parity}: the corresponding codeword is
$\mathbf 1_{R_u}+\mathbf 1_{R_{u'}}$, of weight $2q$. Taking $(a,b,c)=(1,1,1)$
gives $\mathbf 1_{R_u}+\mathbf 1_{C_v}+\mathbf 1_{T_t}$, which by
Remark~\ref{rem:concurrent} has weight $3q-6$ when $L(u,v)\ne t$. For the last
assertion, $d(\Hull(\C_L))=4$ forces $d(\C_L^{\perp})=4$ by the lower bound;
conversely a weight $4$ word of $\C_L^{\perp}$ is an intercalate by
Lemma~\ref{lem:wt4}, and an intercalate always lies in $\C_L$ by
Theorem~\ref{thm:d4}, hence in the hull. Here $q\ge6$ is used: it makes $4<q$,
so that Lemma~\ref{lem:wt4} applies.
\end{proof}

For the I-Ching table the value of $d(\Hull(\C_L))$ can be determined exactly.

\begin{theorem}\label{thm:hull-dyadic}
Let $q=2^m$ with $m\ge2$ and let $L(u,v)=u+v$ on $\F_2^m$. Then
\[
d\bigl(\Hull(\C_{\mathrm{RCD}}(m))\bigr)=\min\{2q,\,3q-6\}
=\begin{cases}
6, & m=2,\\
2q, & m\ge3 .
\end{cases}
\]
For $m\ge3$ the minimum weight codewords are precisely the
$3\binom q2$ sums of two parallel lines.
\end{theorem}

\begin{proof}
The upper bound is Proposition~\ref{prop:hull-dist}. For the lower bound we use
the notation of Lemma~\ref{lem:walsh}. By part~(iv) of that lemma each
$\widehat{\mathsf F}(s)$ is an even integer of absolute value at most $q$, so
$\mathsf F$ is of one of three types. It is a \emph{character} if
$|\widehat{\mathsf F}(s)|=q$ for some $s$, i.e.\ if
$\mathsf F$ is $\pm(-1)^{\langle s,\cdot\rangle}$; then $a\in\{0,q,q/2\}$ is even,
since $m\ge2$. It is a \emph{defect} if $|\widehat{\mathsf F}(s)|=q-2$ for some
$s$, i.e.\ if $\mathsf F$ agrees with $\pm(-1)^{\langle s,\cdot\rangle}$ except at
exactly one point; then $a\in\{1,q-1,q/2\pm1\}$ is odd. Otherwise it is
\emph{small}: $|\widehat{\mathsf F}(s)|\le q-4$ for all $s$. The same applies to
$\mathsf G$ and $\mathsf H$. By Lemma~\ref{lem:hull-parity} the parities of $a,b,c$ agree, so
only three cases occur: one of the three functions is small, or all three are
characters, or all three are defects.

\emph{Case 1: one of the functions is small.} The expression of
Lemma~\ref{lem:walsh}(ii) for $T$ is symmetric in
$\mathsf F,\mathsf G,\mathsf H$, so we may assume that $\mathsf H$ is small. The
estimate of Step~1 of the proof of Theorem~\ref{thm:dyadicmin}, with $q-4$ in
place of $q-2$, gives
\begin{equation}\label{eq:small}
T\le\frac1q\sum_s\bigl|\widehat{\mathsf F}(s)\widehat{\mathsf G}(s)\widehat{\mathsf H}(s)\bigr|
\le\frac{q-4}{q}\sum_s\bigl|\widehat{\mathsf F}(s)\widehat{\mathsf G}(s)\bigr|
\le q(q-4),
\end{equation}
hence $\operatorname{wt}(F)=\tfrac12(q^2-T)\ge2q$.

\emph{Case 2: all three are characters.} As in Step~2 of the proof of
Theorem~\ref{thm:dyadicmin}, $\operatorname{wt}(F)\in\{0,q^2/2,q^2\}$, and
$q^2/2\ge2q$ with equality only for $q=4$.

\emph{Case 3: all three are defects.} Write
$\mathsf F=\mathsf F_0(1-2\cdot\mathbf 1_{\{x\}})$ with
$\mathsf F_0=\varepsilon_1(-1)^{\langle s_1,\cdot\rangle}$, and similarly
$\mathsf G,\mathsf H$ with $y,s_2,\varepsilon_2$ and $w,s_3,\varepsilon_3$; put
$\varepsilon=\varepsilon_1\varepsilon_2\varepsilon_3$.
If $s_1=s_2=s_3$, then $\mathsf F_0(u)\mathsf G_0(v)\mathsf H_0(u+v)=\varepsilon$
for all $u,v$, so $(-1)^{F}=\varepsilon\,(-1)^{F'}$ with
$F'=\mathbf 1_{R_x}+\mathbf 1_{C_y}+\mathbf 1_{D_w}$, the word of
Remark~\ref{rem:concurrent}, of weight $3q-6+4\delta$ where $\delta=[x+y=w]$. For
$\varepsilon=1$ we get $F=F'$, of weight $3q-6$ or $3q-2$; for $\varepsilon=-1$,
$\operatorname{wt}(F)=q^2-3q+6-4\delta\ge q^2-3q+2\ge3q-6$, as $(q-2)(q-4)\ge0$.

If $s_1,s_2,s_3$ are not all equal, then $s_1\ne s_3$ or $s_2\ne s_3$. Since
$\mathsf H=\mathsf H_0-2\mathsf H_0(w)\mathbf 1_{\{w\}}$,
\[
T=T_1-2\mathsf H_0(w)X,\qquad
T_1=\sum_{u,v}\mathsf F(u)\mathsf G(v)\mathsf H_0(u+v),\qquad
X=\sum_{u}\mathsf F(u)\mathsf G(u+w),
\]
and $|X|\le q$. As $\widehat{\mathsf H_0}=\varepsilon_3q\,\delta_{s_3}$,
Lemma~\ref{lem:walsh}(ii) gives
$T_1=\varepsilon_3\widehat{\mathsf F}(s_3)\widehat{\mathsf G}(s_3)$. Moreover
$\widehat{\mathsf F}(s)=\varepsilon_1\bigl(q[s=s_1]-2(-1)^{\langle s_1+s,x\rangle}\bigr)$,
so $|\widehat{\mathsf F}(s_3)|$ is $q-2$ if $s_1=s_3$ and $2$ otherwise, and
likewise for $\mathsf G$. Hence $|T_1|\le2(q-2)$, $T\le4q-4$ and
$\operatorname{wt}(F)\ge\tfrac12(q-2)^2$, which is at least $3q-6$ for $q\ge8$,
because $(q-2)(q-8)\ge0$. For $q=4$ this subcase does not occur: a defect has
$a$ odd, so $\widehat{\mathsf F}(0)=q-2a=\pm2$ and $\mathsf F$ is a defect with
$s_1=0$; likewise we may take $s_2=s_3=0$. In all cases
$\operatorname{wt}(F)\ge\min\{2q,3q-6\}$ for $F\ne0$.

\emph{The words of minimum weight.} Let $m\ge3$, so that $2q<3q-6$, and let
$\operatorname{wt}(F)=2q$. Cases~2 and~3 are excluded, since there
$\operatorname{wt}(F)\ge\min\{q^2/2,3q-6\}>2q$. So we are in Case~1, say with
$\mathsf H$ small, and equality holds throughout~\eqref{eq:small}. Equality in
the last step, the Cauchy--Schwarz inequality for two vectors of the same norm,
forces $|\widehat{\mathsf F}(s)|=|\widehat{\mathsf G}(s)|$ for all $s$; equality in
the second step forces $|\widehat{\mathsf H}(s)|=q-4$ on the common support $N$
of $\widehat{\mathsf F}$ and $\widehat{\mathsf G}$, whence
$|N|\,(q-4)^2\le q^2$ by Parseval's identity for $\mathsf H$; equality in the
first step forces
$\widehat{\mathsf F}(s)\widehat{\mathsf G}(s)\widehat{\mathsf H}(s)\ge0$ for all
$s$. A defect $\mathsf F$ has
$\widehat{\mathsf F}(s)=\varepsilon_1\bigl(q[s=s_1]\pm2\bigr)\ne0$ for all $s$,
which would give $|N|=q$; so neither $\mathsf F$ nor $\mathsf G$ is a defect. If
$\mathsf F$ and $\mathsf G$ are both small, the same argument applied to each of
the three functions shows that
$\widehat{\mathsf F},\widehat{\mathsf G},\widehat{\mathsf H}$ have absolute value
$q-4$ on $N$ and vanish elsewhere, so $|N|(q-4)^2=q^2$, that is $q=8$ and
$|N|=4$. But then $\sum_s\widehat{\mathsf F}(s)=q\,\mathsf F(0)=\pm8$, by
Fourier inversion at $0$, is a sum of four terms $\pm4$, so $\widehat{\mathsf F}(s)<0$ for an odd number of
$s\in N$, likewise for $\mathsf G$ and $\mathsf H$, and
$\prod_{s\in N}\widehat{\mathsf F}(s)\widehat{\mathsf G}(s)\widehat{\mathsf H}(s)<0$,
a contradiction. Hence, say, $\mathsf F=\varepsilon_1(-1)^{\langle s,\cdot\rangle}$
is a character. Then
$\widehat{\mathsf G}(s)^2=\widehat{\mathsf F}(s)^2=q^2$, so
$\mathsf G=\varepsilon_2(-1)^{\langle s,\cdot\rangle}$. Now
$T=\varepsilon_1\varepsilon_2\,q\,\widehat{\mathsf H}(s)=q(q-4)$, so $\mathsf H$
agrees with $\varepsilon_1\varepsilon_2(-1)^{\langle s,\cdot\rangle}$ except at
exactly two points $w\ne w'$. Consequently $(-1)^{F(u,v)}=-1$ exactly when
$u+v\in\{w,w'\}$, that is $F=\mathbf 1_{D_w}+\mathbf 1_{D_{w'}}$. If $\mathsf F$
or $\mathsf G$ is the small function we obtain in the same way the sum of two
rows or of two columns. Conversely each of the $3\binom q2$ sums
$\mathbf 1_\ell+\mathbf 1_{\ell'}$ of two parallel lines lies in the hull and has
weight $2q$ by Proposition~\ref{prop:hull-dist}.
\end{proof}

\begin{example}\label{ex:hull-dist}
Theorem~\ref{thm:hull-dyadic} is confirmed by computation, which moreover gives
$d(\Hull(\C_L))=2q=16$ for each of the four Latin squares of order $8$
coordinatised by $\Z_8$, $\Z_4\times\Z_2$, $\F_2^3$ and by the $N_2$ loop of
Example~\ref{ex:N2order8}, the numbers of minimum weight words being
$156$, $124$, $84$ and $136$. By
contrast the square $L^{*}$ of Theorem~\ref{thm:cex} has
$d(\Hull(\C_{L^{*}}))=4$, the unique minimum weight word being the swapped
intercalate. For $q=4$ the second term of Proposition~\ref{prop:hull-dist} is
smaller: the dyadic table has $d(\Hull)=6=3q-6$, while for $\Z_4$ the code $\C_L$
is self-orthogonal, so $\Hull(\C_L)=\C_L$ and $d(\Hull)=4$.
\end{example}

\subsection{Comparison with the hull of a net}
\label{ss:dougherty}

Theorem~\ref{thm:hullL} should be compared with the results of
Dougherty~\cite{Dougherty93,Dougherty96}, who studies the two codes
\[
\Hull_p(\mathcal N)=\C_p(\mathcal N)\cap\C_p(\mathcal N)^{\perp},
\qquad
H_p(\mathcal N)=\bigl\langle\, \ell-\ell' \ :\ \ell,\ell' \text{ parallel lines}\,\bigr\rangle
\]
attached to a $k$-net $\mathcal N=\mathcal N_k$ of order $n$ with $p\mid n$.
Since $\Hull(C)=\Hull(C^{\perp})$, we have
$\Hull_2(\mathcal N_3(L))=\Hull(\C_L)$, so
Theorem~\ref{thm:hullL} determines the first of them for every Latin square of
even order. We collect the facts from~\cite{Dougherty96,DoughertyThesis} that
we need.

\begin{theorem}[Dougherty]\label{thm:doug}
Let $\mathcal N_k$ be a $k$-net of order $n$ with $k\le n$, and let $p$ be a prime
dividing $n$. Recall from~\cite{Dougherty96} that an \emph{$s$-transversal} of
$\mathcal N_k$ is a set of $sn$ points meeting every line in exactly $s$ points, a
$1$-transversal being a transversal in the usual sense.
\begin{enumerate}
\item[(i)] $H_p(\mathcal N_k)\subseteq\Hull_p(\mathcal N_k)$, and
$\dim\C_p(\mathcal N_k)-\dim H_p(\mathcal N_k)\le k$, since
$\C_p(\mathcal N_k)=\langle \mathbf 1_{\ell_1},\dots,\mathbf 1_{\ell_k},H_p(\mathcal N_k)\rangle$
for lines $\ell_j$ of the successive parallel classes
{\rm\cite[p.~125 and the proof of Thm.~2.2]{Dougherty96}}.
\item[(ii)] If $\mathcal N_k$ has an $s$-transversal with $p\nmid s$, or if
$k\not\equiv1\pmod p$, then
$\dim\C_p(\mathcal N_k)-\dim H_p(\mathcal N_k)=k$ {\rm\cite[Thm.~2.2]{Dougherty96}}.
\item[(iii)] If $\pi$ is an affine plane of order $n$, that is if $k=n+1$, then
$\Hull_p(\pi)=H_p(\pi)$, of codimension $n$ in $\C_p(\pi)$
{\rm\cite[Thm.~2.4]{Dougherty96}}.
\item[(iv)] If $k\not\equiv1\pmod p$ then $\Hull_p(\mathcal N_k)=H_p(\mathcal N_k)$.
In general $H_p(\mathcal N_k)$ has codimension $0$ or $1$ in
$\Hull_p(\mathcal N_k)$, and when the codimension is $1$,
$\Hull_p(\mathcal N_k)=\bigl\langle H_p(\mathcal N_k),\ \mathbf 1_{\ell_1}+\cdots+\mathbf 1_{\ell_k}\bigr\rangle$
with $\ell_j$ any line of the $j$-th parallel class
{\rm\cite[Prop.~2.3, Prop.~2.4 and the discussion following it]{DoughertyThesis}}.
\item[(v)] If $k=rp+1$, if $n\ne rp$ and if $\mathcal N_k$ has a transversal, then
$H_p(\mathcal N_k)\subsetneq\Hull_p(\mathcal N_k)$ and
$\dim\C_p(\mathcal N_k)-\dim\Hull_p(\mathcal N_k)=rp$
{\rm\cite[Prop.~2.1 and its proof]{DoughertyThesis}}.
\item[(vi)] Let $p=2$ and let $n$ be even. If some dependency
$\sum_{j}\sum_i a^j_i\mathbf 1_{\ell^j_i}=0$ among the lines has an odd number of
nonzero coefficients in some parallel class, then
$\dim\C_2(\mathcal N_k)-\dim H_2(\mathcal N_k)<k$, and $\mathcal N_k$ has no
$s$-transversal with $s$ odd and does not extend
{\rm\cite[Lem.~3.2]{Dougherty96}}.
\item[(vii)] Let $n\equiv2\pmod4$ and $k=3$. Then
$\dim H_2(\mathcal N_3)-\dim H_2(\mathcal N_2)=n-2$; and if
$\dim\C_2(\mathcal N_3)-\dim\C_2(\mathcal N_2)<n-1$, then
$\dim\C_2(\mathcal N_3)-\dim H_2(\mathcal N_3)\ne3$ and $\mathcal N_3$ has no
$s$-transversal with $s$ odd {\rm\cite[Thm.~3.2 and its proof]{Dougherty96}}.
\end{enumerate}
\end{theorem}

Items (iv) and (v) are quoted from the thesis~\cite{DoughertyThesis}, on
which~\cite{Dougherty93} is based; the remaining items are
from~\cite{Dougherty96}.

The case of interest here is $p=2$ and $k=3$, and it is precisely the case
$k\equiv1\pmod p$ excluded from Theorem~\ref{thm:doug}(ii) and (iv): for a
$3$-net of even order the dichotomy may go either way, and
Theorem~\ref{thm:doug}(v) resolves it only under the hypothesis that a
transversal exists. Item (vi) isolates the
mechanism, and item (vii) settles one implication when $n\equiv2\pmod4$. Theorem~\ref{thm:hullL} allows us to complete
the picture for all even orders.
Recall that $h(L)=\dim\operatorname{Hom}(G,\F_2)$ from
Section~\ref{sec:latin}, and that $h(L)\ge1$ if and only if $L$ has a subsquare
of order $q/2$ (Remark~\ref{rem:loop}(ii)).

\begin{theorem}\label{thm:hullvsH}
Let $L$ be a Latin square of even order $q$, with parallel classes
$\{R_u\},\{C_v\},\{T_t\}$. Then, for every choice of $u,v,t$,
\[
\Hull_2(\mathcal N_3(L))
=\bigl\langle\, H_2(\mathcal N_3(L)),\ \mathbf 1_{R_u}+\mathbf 1_{C_v}+\mathbf 1_{T_t}\,\bigr\rangle ,
\]
and
\[
\dim\Hull_2(\mathcal N_3(L))-\dim H_2(\mathcal N_3(L))=
\begin{cases}
0, & \text{if $q\equiv2\pmod 4$ and $h(L)=1$},\\[2pt]
1, & \text{otherwise.}
\end{cases}
\]
Equivalently, $\dim\C_2(\mathcal N_3(L))-\dim H_2(\mathcal N_3(L))$ equals $2$ in
the first case and $3$ in the second.
\end{theorem}

\begin{proof}
\emph{Step 1: the description of the hull.} Two parallel lines are disjoint and
each line has $q\equiv0\pmod 2$ points, so $\mathbf 1_\ell+\mathbf 1_{\ell'}$ is
orthogonal to every line of its own parallel class; it is orthogonal to a line
$\ell''$ of another class because $\ell$ and $\ell'$ each meet $\ell''$ once.
Hence $H_2\subseteq\C_2(\mathcal N_3)^{\perp}$, and as $H_2\subseteq\C_2(\mathcal N_3)$
we get $H_2\subseteq\Hull_2$, which is Theorem~\ref{thm:doug}(i). Any two lines of
the same parallel class are congruent modulo $H_2$, so
$\C_2(\mathcal N_3)=\langle \mathbf 1_{R_u},\mathbf 1_{C_v},\mathbf 1_{T_t}\rangle+H_2$;
this is the argument of \cite[Thm.~2.6]{DoughertyThesis}. Let
$w=a\mathbf 1_{R_u}+b\mathbf 1_{C_v}+c\mathbf 1_{T_t}+z$ with $z\in H_2$ and
$a,b,c\in\F_2$. Pairing $w$ with a row gives $b+c$, with a column gives $a+c$ and
with a symbol class gives $a+b$, since a line is orthogonal to every line of its
own class and meets each line of the other two classes once. Thus $w\in\Hull_2$
if and only if $a=b=c$, which proves the displayed description of $\Hull_2$. It
also shows that $\Hull_2$ has codimension $2$ in $\C_2(\mathcal N_3)$ when the
three classes $\bar r,\bar c,\bar t$ of $\mathbf 1_{R_u},\mathbf 1_{C_v},\mathbf 1_{T_t}$
are independent modulo $H_2$; in fact that codimension is $2$ unconditionally, by
Theorem~\ref{thm:hullL}.

\emph{Step 2: when the adjoined vector is already in $H_2$.} Put
$w_0=\mathbf 1_{R_u}+\mathbf 1_{C_v}+\mathbf 1_{T_t}$. By Step 1 the codimension of
$H_2$ in $\Hull_2$ is $1$ unless $w_0\in H_2$, and the quotient
$V=\C_2(\mathcal N_3)/H_2$ is spanned by $\bar r,\bar c,\bar t$, so
$w_0\in H_2$ if and only if $\bar r+\bar c+\bar t=0$ in $V$. The relations in $V$
are the reductions of the linear dependencies among the $3q$ lines. Such a
dependency is a triple of maps $\alpha,\beta,\gamma:G\to\F_2$ with
$\sum_u\alpha(u)\mathbf 1_{R_u}+\sum_v\beta(v)\mathbf 1_{C_v}+\sum_t\gamma(t)\mathbf 1_{T_t}=0$;
evaluating at the cell $(u,v)$ this says
\begin{equation}\label{eq:dep}
\alpha(u)+\beta(v)+\gamma\bigl(L(u,v)\bigr)=0\qquad(u,v\in G),
\end{equation}
and its reduction modulo $H_2$ is $a\bar r+b\bar c+c\bar t=0$, where
$a=|\alpha^{-1}(1)|$, $b=|\beta^{-1}(1)|$, $c=|\gamma^{-1}(1)|$ are read modulo
$2$. Hence $w_0\in H_2$ if and only if \eqref{eq:dep} has a solution with $a$, $b$
and $c$ all odd.

Fix $v_0$ and let $\sigma(u)=L(u,v_0)$, a bijection of $G$. Setting $v=v_0$
in~\eqref{eq:dep} gives $\gamma\circ\sigma=\alpha+\beta(v_0)$, so $c=a$ or
$c=q-a$, and $c\equiv a\pmod 2$ because $q$ is even; symmetrically
$b\equiv a\pmod2$. So the three parities always agree.

The solutions of~\eqref{eq:dep} form an $\F_2$-space containing the
two-dimensional space of constant solutions $(c_1,c_2,c_3)$ with
$c_1+c_2+c_3=0$, and adding a constant to $\alpha$ replaces $a$ by $q-a$, of the
same parity. Permuting rows, columns and symbols changes neither $H_2$ nor
$\Hull_2$ nor these parities, so we may normalise $L$ so that its first row and
first column are the identity permutation and restrict attention to solutions
with $\alpha(e)=\beta(e)=\gamma(e)=0$. Setting $v=e$ and then $u=e$
in~\eqref{eq:dep} gives $\gamma=\alpha$ and $\gamma=\beta$, so
$\alpha=\beta=\gamma=:\varphi$ with $\varphi(u*v)=\varphi(u)+\varphi(v)$: these
normalised solutions are exactly the loop homomorphisms
$\varphi:(G,*)\to(\F_2,+)$, a space of dimension $h(L)$. If $\varphi\ne0$, choose
$u$ with $\varphi(u)=1$; then $v\mapsto u*v$ is a bijection carrying
$\varphi^{-1}(0)$ onto $\varphi^{-1}(1)$, so $a=|\varphi^{-1}(1)|=q/2$.

Therefore some solution of \eqref{eq:dep} has $a$ odd if and only if $h(L)\ge1$
and $q/2$ is odd, that is if and only if $q\equiv2\pmod4$ and $h(L)\ge1$; and
when $q\equiv2\pmod4$ we have $2\,\|\,q$, so Theorem~\ref{thm:moorhouse} forces
$h(L)\le1$. The final sentence of the statement follows from
Theorem~\ref{thm:hullL}, by which $\dim\C_2(\mathcal N_3)-\dim\Hull_2=2$ for every
Latin square of even order.
\end{proof}

\begin{corollary}\label{cor:dimH2}
Let $L$ be a Latin square of even order $q$. Then
\[
\dim H_2(\mathcal N_3(L))=
\begin{cases}
3q-5, & q\equiv 2\pmod 4,\\[2pt]
3q-5-h(L), & q\equiv 0\pmod 4 .
\end{cases}
\]
In particular, for $q\equiv2\pmod4$ the dimension of $H_2(\mathcal N_3(L))$ is the
same for every Latin square of order $q$, although that of
$\C_2(\mathcal N_3(L))=3q-2-h(L)$ is not.
\end{corollary}

The case $q\equiv2\pmod 4$ of Corollary~\ref{cor:dimH2} is not new: it is
contained in Theorem~\ref{thm:doug}(vii), since combining
$\dim H_2(\mathcal N_3)-\dim H_2(\mathcal N_2)=q-2$ there with
$\dim H_2(\mathcal N_2)=\dim\C_2(\mathcal N_2)-2=2q-3$, which is
Theorem~\ref{thm:doug}(ii) at $k=2$, gives $\dim H_2(\mathcal N_3)=3q-5$
directly. What is new is the case $4\mid q$, where the answer depends on $L$
through $h(L)$, and the uniform statement covering both.

\begin{proof}
By Theorem~\ref{thm:hullL}, $\dim\Hull_2(\mathcal N_3(L))=3q-4-h(L)$. If
$q\equiv0\pmod 4$, or if $q\equiv2\pmod4$ and $h(L)=0$, then
Theorem~\ref{thm:hullvsH} gives $\dim H_2=\dim\Hull_2-1=3q-5-h(L)$, and in the
second of these cases $h(L)=0$. If $q\equiv2\pmod4$ and $h(L)=1$, then
$\dim H_2=\dim\Hull_2=3q-5$.
\end{proof}

\begin{example}[Order six, after Dougherty]\label{ex:order6}
For $q=6$ Corollary~\ref{cor:dimH2} gives $\dim H_2(\mathcal N_3(L))=13$ for
\emph{every} Latin square of order $6$, while
$\dim\C_2(\mathcal N_3(L))=16-h(L)$ equals $15$ when $h(L)=1$ and $16$ when
$h(L)=0$. This is exactly the computation reported in
\cite[Ex.~2.1]{DoughertyThesis}: of the $22$ isotopy classes of Latin squares of
order $6$ determined by Fisher and Yates~\cite{FisherYates}, six have
$\dim\C_2(\mathcal N_3)=15$ and $\dim H_2=13$, and the remaining sixteen have
$\dim\C_2(\mathcal N_3)=16$ and $\dim H_2=13$.

We have checked Theorem~\ref{thm:hullvsH} exhaustively in this order. Generating
all $9408$ reduced Latin squares of order $6$ and partitioning them into isotopy
classes returns the $22$ classes of Fisher and Yates, and the four conditions
\[
h(L)=1,\qquad
\rank_2\mathcal N_3(L)=15,\qquad
L\ \text{has a subsquare of order }3,\qquad
\Hull_2(\mathcal N_3(L))=H_2(\mathcal N_3(L))
\]
hold for the same six classes and fail for the other sixteen, for which
$\dim\Hull_2=\dim H_2+1=14$. In all $22$ classes $\dim H_2=13$, as
Corollary~\ref{cor:dimH2} predicts. The six exceptional classes include the
circulant table of $\Z_6$ and the Cayley table of $S_3$, and none of them has a
transversal, in accordance with \cite[Thm.~4.1]{DoughertyThesis} and
Remark~\ref{rem:doug-consistency} below.
\end{example}

Thus the analogue of Theorem~\ref{thm:doug}(iii) for $3$-nets does hold for some
squares of order $q\equiv2\pmod 4$, and never for squares of order divisible by
$4$; in the latter case it fails by exactly one dimension. In particular it fails
for every order $q=2^m$ with $m\ge2$, and so for the I-Ching table.

\begin{example}[The affine plane of order two]\label{ex:order2}
The case $q=2$, $m=1$, is the only one in which a $3$-net is also an affine
plane, $k=3=n+1$, and it is where the two branches of
Theorem~\ref{thm:hullvsH} meet. The six lines of $AG(2,2)$ are the six pairs of
points of $\F_2^2$, in three parallel classes, and taking any two classes as
coordinates gives the Latin square $L(u,v)=u+v$ on $\F_2$; this threefold
symmetry is the factor $S_3$ of Corollary~\ref{cor:aut}. With $h(L)=m=1$,
Corollary~\ref{cor:dimCL} gives $\C_L=[4,1,4]=\{0000,1111\}$, while
$\C_L^{\perp}=[4,3,2]$ is the even weight code of length $4$, whose six words of
weight $2$ are exactly the six lines, as in Theorem~\ref{thm:dyadicmin}. The
unique intercalate of $L$ is the whole square, and $A_4(\C_L)=I(L)=1$, in
agreement with Corollary~\ref{cor:iching-d4}. Theorem~\ref{thm:hullL} gives
$\dim\Hull(\C_L)=1$, so that $\C_L$ is self-orthogonal, and
Corollary~\ref{cor:dimH2} gives $\dim H_2=1$.

Since $q\equiv2\pmod4$ and $h(L)=1$, Theorem~\ref{thm:hullvsH} places this square
in the exceptional case $\Hull_2=H_2$. The same conclusion follows from
Theorem~\ref{thm:doug}(iii), because $\mathcal N_3$ is here an affine plane, so
the two statements agree on their unique common instance.
Theorem~\ref{thm:doug}(v), by contrast, would be contradicted; its hypothesis
$n\ne rp$ excludes precisely this case, $n=2$ with $r=1$ and $p=2$.
\end{example}

\begin{remark}\label{rem:doug-consistency}
Theorem~\ref{thm:hullvsH} is consistent with, and sharpens,
Theorem~\ref{thm:doug}(v): a $3$-net of even order $q>2$ with a transversal must
fall in the second case, and there $\dim\C_2-\dim\Hull_2=2=rp$ with $r=1$,
$p=2$, in agreement with Theorem~\ref{thm:hullL}. What
Theorem~\ref{thm:hullvsH} adds is that the transversal hypothesis may be dropped
when $4\mid q$ but not when $q\equiv2\pmod 4$. That this is the right dividing
line is already visible in Theorem~\ref{thm:doug}(vii): by~\eqref{eq:rho} the last
rank increment is $d_3=\rho_3=q-1-h(L)$, so for $q\equiv2\pmod4$ the exceptional
case $h(L)=1$ of Theorem~\ref{thm:hullvsH} is exactly the case $d_3<q-1$, in
which Dougherty shows that $\dim\C_2(\mathcal N_3)-\dim H_2(\mathcal N_3)\ne3$
and that $\mathcal N_3(L)$ has no odd $s$-transversal, hence no transversal and no
extension to a $4$-net. Theorem~\ref{thm:hullvsH} supplies the converse
implication in that order, and settles the case $4\mid q$, to which
Theorem~\ref{thm:doug}(vii) does not apply: there $d_3<q-1$ whenever $h(L)\ge1$
and yet the codimension is always $3$. The $3$-net of $\F_2^3$ illustrates this,
having $d_3=4<7$ and nevertheless extending to $AG(2,8)$ by
Proposition~\ref{prop:mols}.

\end{remark}

\begin{remark}\label{rem:concurrent}
By Lemma~\ref{lem:wtformula} with $a=b=c=1$, the adjoined vector
$\mathbf 1_{R_u}+\mathbf 1_{C_v}+\mathbf 1_{T_t}$ has weight $3q-6+4z$, where
$z=1$ if $L(u,v)=t$ and $z=0$ otherwise; that is, weight $3q-2$ if the three
chosen lines are concurrent and weight $3q-6$ otherwise. For $q=8$ these are $22$ and
$18$; both were confirmed by computation for all six Latin squares of
Table~\ref{tab:order8}, in each of which
$\dim\Hull_2=\dim H_2+1$ and
$\dim\C_2(\mathcal N_3)-\dim H_2=3$, as Theorem~\ref{thm:hullvsH} requires since
$4\mid 8$.
\end{remark}

\subsection{The order-8 table}

Table~\ref{tab:order8} lists the invariants for all five groups of order $8$
together with the $N_2$ loop of Example~\ref{ex:N2order8}. These six squares are
not a classification (Remark~\ref{rem:scope}); they are chosen so as to realise
every possible value of $h(L)$, hence every possible dimension of $\C_L$. All
values were obtained by exhaustive enumeration of the dual code followed by the
MacWilliams transform. This table and the other numerical statements of the
paper, namely those of the examples, of Table~\ref{tab:order4}, of
Remarks~\ref{rem:q4} and~\ref{rem:concurrent} and of the paragraph following
Theorem~\ref{thm:cex}, can be recomputed with the script
\texttt{computations/verify\_computations.py} in the repository cited after the
Conclusion.

\begin{table}[ht]
\centering
\begin{tabular}{lccccccc}
\hline
$L$ & $h(L)$ & $\rho_3$ & $\operatorname{rank}_2\mathcal N_3$ & $\C_L$ & $A_d=I(L)$ & $\dim H_2$ & $\dim\Hull$\\
\hline
$N_2$ loop            & $0$ & $7$ & $22$ & $[64,42,6]$ & $0$   & $19$ & $20$\\
$\Z_8$         & $1$ & $6$ & $21$ & $[64,43,4]$ & $16$  & $18$ & $19$\\
$\Z_4\times\Z_2$ & $2$ & $5$ & $20$ & $[64,44,4]$ & $48$ & $17$ & $18$\\
$D_4$                 & $2$ & $5$ & $20$ & $[64,44,4]$ & $80$  & $17$ & $18$\\
$Q_8$                 & $2$ & $5$ & $20$ & $[64,44,4]$ & $16$  & $17$ & $18$\\
$\F_2^3$ (I-Ching) & $3$ & $4$ & $19$ & $[64,45,4]$ & $112$ & $16$ & $17$\\
\hline
\end{tabular}
\caption{Invariants of $\C_L$ for Latin squares of order $8$. In every
case $d(\C_L^{\perp})=8$ (Theorem~\ref{thm:dyadicmin} and computation), the number of minimum weight codewords equals
the number of intercalates (Theorem~\ref{thm:d4}),
$\dim\C_2(\mathcal N_3)-\dim H_2=3$ and
$\dim\Hull=\dim H_2+1$, as Theorem~\ref{thm:hullvsH} requires since $4\mid 8$. The
I-Ching table is the unique dimension-maximiser among \emph{all} Latin squares of
order $8$, by Corollary~\ref{cor:extremal} and Remark~\ref{rem:scope}, and not
merely among the six listed.
The increment $\rho_3=q-1-h(L)$ is that of \eqref{eq:rho}; see
Remark~\ref{rem:conj13}.}
\label{tab:order8}
\end{table}

\section{Conclusion}
We studied the binary codes obtained from the $8\times 8$ I-Ching table by parity
checks along rows, columns and dyadic diagonals, together with their $m$-gram
generalizations. The row-column-dyadic code is the dual of the binary code of
the $3$-net of $\F_2^m$, which places it in a family indexed by the Latin
squares of order $q$, and within that family the I-Ching table is extremal. Up
to isotopy it is the unique Latin square of order $2^m$ whose code has maximal
dimension, and the unique one with the largest possible number $q^2(q-1)/4$ of
minimum weight words, these being the intercalates. Its dual attains the upper
bound $q$ on the minimum distance, with the lines as the only minimum weight
words; this is not automatic, since for every $m\ge3$ there are Latin squares
of order $2^m$ whose net code has minimum weight $4$. The description of the
minimum weight words rests on a character sum estimate and yields the full
automorphism group $G^2\rtimes(GL(m,2)\times S_3)$. For order $8$ the I-Ching
table is moreover the only Latin square belonging to a complete set of mutually
orthogonal Latin squares.

Along the way we determined the hull dimension of $\C_L$ and the dimension of
the code generated by differences of parallel lines for every Latin square of
even order, and thereby fixed the exact range of validity, for $3$-nets, of
Dougherty's theorem that the hull of an affine plane is generated by such
differences: it holds only in order $q\equiv2\pmod 4$ and only when the square
has a subsquare of order $q/2$.

We do not know for which Latin squares of even order the net code has minimum
weight less than $q$; our construction requires a subsquare of order $q/2$. It
would also be of interest to determine the minimum weight words of the code of a
Latin square with no intercalate.

\section*{Formal verification}
The numbered statements of Sections~\ref{sec:prelim}--\ref{sec:latin} whose
proofs are given in this paper have been formalised in the proof assistant
Lean~4~\cite{Lean4} (version 4.34.0) with its mathematical library
Mathlib~\cite{Mathlib}. The formalisation is a single file of about $14\,000$
lines; it contains no unproved statement, and the command
\texttt{\#print axioms}, applied to $101$ of its main theorems, reports only the
three standard axioms \texttt{propext}, \texttt{Classical.choice} and
\texttt{Quot.sound}. This includes the case $p=2$ of Moorhouse's theorem in the
form proved after Corollary~\ref{cor:extremal}, the classification of the minimum
weight words in Theorems~\ref{thm:dyadicmin} and~\ref{thm:hull-dyadic}, and the
isomorphisms of Theorem~\ref{thm:aut-rc} and Corollary~\ref{cor:aut}. Not
formalised are the results quoted from the literature
(Theorem~\ref{thm:moorhouse} for odd $p$, Theorem~\ref{thm:doug}(ii)--(vii), the
uniqueness of the projective plane of order $8$ used in
Proposition~\ref{prop:mols}, and Proposition~\ref{prop:dichotomy}(i)), the remarks
and the numerical examples other than the parameters of the $8\times8$ table.
Lemma~\ref{lem:incidence-dual} is formalised for the nets of Latin squares, the
only case used here, and
Proposition~\ref{prop:hull-dist} through its ingredients, the
inclusions of the hull in $\C_L$ and $\C_L^\perp$ and the weights of the words
attaining the upper bound, rather than as a single inequality between minimum
distances. The Lean source and a table matching each numbered statement with its
formal counterpart are available at
\url{https://github.com/ctryggoggo1/iching-latin-square-lean}; the version
described here is archived at \url{https://doi.org/10.5281/zenodo.25661056}.
The same
repository contains the script that recomputes the numerical statements of the
paper, which are not part of the formalisation.

\section*{Use of AI tools}
The author used Claude Fable~5.2 (Anthropic) in the preparation of this article
and Claude Code (Anthropic, model Claude Opus~5.6) in the formal verification.
The tools were used to draft and revise parts of the text and of the proofs, and
to write and debug the Lean~4 code. The author has checked all mathematical
content and takes full responsibility for it; the correctness of the formalised
statements is established by the Lean kernel and does not depend on how the code
was written.

\section*{Acknowledgement}
This research (J.-L. Kim) was supported in part by Basic Science Research Program through the National Research Foundation of Korea (NRF) funded by the Ministry of Science and ICT under Grant No. RS-2025-24534992.


\begin{thebibliography}{9}

\bibitem{AssmusKey}
E. F. Assmus Jr. and J. D. Key, \emph{Designs and their Codes}, Cambridge
University Press, 1992.

\bibitem{BethJungnickelLenz}
T. Beth, D. Jungnickel, and H. Lenz, \emph{Design Theory}, 2nd ed., vol.~1,
Cambridge University Press, 1999.

\bibitem{Cavenagh08}
N. J. Cavenagh, ``The theory and application of Latin bitrades: a survey,''
\emph{Math. Slovaca}, 58(6), 691--718, 2008.

\bibitem{DelsarteGoethalsMacWilliams}
P. Delsarte, J.-M. Goethals, and F. J. MacWilliams, ``On generalized
Reed--Muller codes and their relatives,'' \emph{Inform. and Control}, 16,
403--442, 1970.

\bibitem{DenesKeedwell}
J. D\'enes and A. D. Keedwell, \emph{Latin Squares and their Applications},
Academic Press, New York--London, 1974.

\bibitem{DoughertyThesis}
S. T. Dougherty, \emph{Nets and their codes}, Ph.D. thesis, Lehigh University,
1992.

\bibitem{Dougherty93}
S. T. Dougherty, ``Nets and their codes,''
\emph{Des. Codes Cryptogr.}, 3, 315--331, 1993.

\bibitem{Dougherty94}
S. T. Dougherty, ``A coding-theoretic solution to the 36 officer problem,''
\emph{Des. Codes Cryptogr.}, 4, 123--128, 1994.

\bibitem{Dougherty96}
S. T. Dougherty, ``Planes, nets, and codes,''
\emph{Math. J. Okayama Univ.}, 38, 123--143, 1996.

\bibitem{DukesHoward}
P. Dukes and L. Howard, ``Group divisible designs in MOLS of order ten,''
\emph{Des. Codes Cryptogr.}, 71, 283--291, 2014.

\bibitem{FisherYates}
R. A. Fisher and F. Yates, ``The $6\times 6$ Latin squares,''
\emph{Proc. Cambridge Philos. Soc.}, 30, 492--507, 1934.

\bibitem{Goldenberg}
D. S. Goldenberg, ``The algebra of the I Ching and its philosophical implications,'' \emph{J. Chin. Philos.}, 2(2), 149--179, 1975. 

\bibitem{HallSwiftWalker}
M. Hall, J. D. Swift, and R. J. Walker, ``Uniqueness of the projective plane of
order eight,'' \emph{Math. Comp.}, 10, 186--194, 1956.

\bibitem{HowardMyrvold}
L. Howard and W. Myrvold, ``A counterexample to Moorhouse's conjecture on the
rank of nets,'' \emph{Bull. Inst. Combin. Appl.}, 60, 101--105, 2010.

\bibitem{HuPetoukhovPetukhova2017}
Z. Hu, S. V. Petoukhov, and E. S. Petukhova,
``I-Ching, dyadic groups of binary numbers and the geno-logic coding in living bodies,''
\emph{Prog. Biophys. Mol. Biol.}, 131, 354--368, 2017.

\bibitem{HuffmanKimSole}
W. C. Huffman, J.-L. Kim, and P. Sol\'{e},
\emph{Concise Encyclopedia of Coding Theory},
Chapman and Hall/CRC, 2021.

\bibitem{HuffmanPless}
W. C. Huffman and V. Pless,
\emph{Fundamentals of Error-Correcting Codes},
Cambridge University Press, 2003.

\bibitem{Jose24_2012}
M.~V.~Jos\'e, E.~R.~Morgado, R.~S\'anchez, and T.~Govezensky,
``The 24 possible algebraic representations of the standard genetic code in six or in three dimensions,''
\emph{Adv. Stud. Biol.}, 4, 119--152, 2012.

\bibitem{KimHexagram}
J.-L. Kim, ``Extremal diagonal-coherent binary codes: shortened Hamming cores,
deep holes, and the 64 I-Ching hexagrams,'' arXiv:2610.33676 [math.CO], 2026.

\bibitem{KolesovaLamThiel}
G. Kolesova, C. W. H. Lam, and L. Thiel, ``On the number of $8\times 8$ Latin
squares,'' \emph{J. Combin. Theory Ser. A}, 54, 143--148, 1990.

\bibitem{KotzigLindnerRosa}
A. Kotzig, C. C. Lindner, and A. Rosa, ``Latin squares with no subsquares of
order two and disjoint Steiner triple systems,''
\emph{Utilitas Math.}, 9, 95--106, 1976.

\bibitem{LamThielSwiercz}
C. W. H. Lam, L. Thiel, and S. Swiercz, ``The non-existence of finite projective
planes of order 10,'' \emph{Canad. J. Math.}, 41, 1117--1123, 1989.

\bibitem{YanzhongLi}
Y. Li, ``The mathematical structure of the I Ching's sixty-four hexagrams: A reinterpretation based on two's complement systems,'' (April 07, 2026). Available at SSRN: https://ssrn.com/abstract=6534259

\bibitem{MacWilliamsSloane}
F. J. MacWilliams and N. J. A. Sloane,
\emph{The Theory of Error-Correcting Codes},
North-Holland, 1977.

\bibitem{Mathlib}
The mathlib Community, ``The Lean mathematical library,'' in \emph{Proc. 9th ACM
SIGPLAN Int. Conf. on Certified Programs and Proofs (CPP 2020)}, 367--381, ACM,
2020.

\bibitem{McKayWanless}
B. D. McKay and I. M. Wanless, ``Most Latin squares have many subsquares,''
\emph{J. Combin. Theory Ser. A}, 86, 323--347, 1999.

\bibitem{Moorhouse91}
G. E. Moorhouse, ``Bruck nets, codes, and characters of loops,''
\emph{Des. Codes Cryptogr.}, 1, 7--29, 1991.

\bibitem{Moorhouse93}
G. E. Moorhouse, ``On codes of Bruck nets and projective planes,'' in
\emph{Coding Theory, Design Theory, Group Theory} (Proc. Marshall Hall Conf.),
D. Jungnickel and S. A. Vanstone, eds., Wiley, 1993, 237--242.

\bibitem{Moorhouse06}
G. E. Moorhouse, ``Ranks of nets,''
\emph{Quasigroups Related Systems}, 14, 61--72, 2006.

\bibitem{Lean4}
L. de Moura and S. Ullrich, ``The Lean 4 theorem prover and programming
language,'' in \emph{Automated Deduction -- CADE 28}, Lecture Notes in Computer
Science 12699, 625--635, Springer, 2021.

\bibitem{Peeters95}
R. Peeters, ``On the $p$-ranks of net graphs,''
\emph{Des. Codes Cryptogr.}, 5, 139--153, 1995.

\bibitem{SanchezLie2006}
R.~S\'anchez, R.~Grau, and E.~Morgado,
``A novel Lie algebra of the genetic code over the Galois field of four DNA bases,''
\emph{Math. Biosci.}, 202(1), 156--174, 2006.

\bibitem{SanchezGF64_2005}
R.~S\'anchez, L.~A.~Perfetti, R.~Grau, and E.~R.~Morgado,
``A new DNA sequences vector space on a genetic code Galois field,''
\emph{MATCH Commun. Math. Comput. Chem.},
54(1), 3--28, 2005.

\bibitem{WilhelmWilhelm_1995}
H. Wilhelm, R. Wilhelm, Understanding the I Ching: the Wilhelm Lectures on
the ``Book of Changes,'' Princeton University Press, Princeton, 1995.

\end{thebibliography}
\end{document}